\pdfoutput=1
\documentclass[11pt,a4paper]{article}

\usepackage[margin=1in]{geometry}
\usepackage{setspace}
\usepackage{cite}
\usepackage{amsmath,amssymb,amsfonts}
\usepackage{graphicx}
\usepackage{booktabs}
\usepackage{tabularx}
\usepackage{multirow}
\usepackage[table]{xcolor}
\usepackage{tikz}
\usetikzlibrary{arrows.meta, positioning, fit}

\usepackage{pgfplots}
\pgfplotsset{compat=1.18}
\usepgfplotslibrary{groupplots}
\usepgfplotslibrary{fillbetween}
\usetikzlibrary{pgfplots.colorbrewer}

\usepackage{numprint}
\usepackage{placeins}
\usepackage{float}

\usepackage{microtype}
\usepackage[colorlinks=true,linkcolor=blue,citecolor=blue,urlcolor=blue]{hyperref}

\providecommand{\Description}[1]{}
\newlength{\colsep}
\title{\textbf{From Heuristics to Graph Neural Networks: A Systematic Experimental Benchmark of Modularity-Based Graph Clustering}}

\author{
  Adil Chhabra\textsuperscript{1},
  Kenneth Langedal\textsuperscript{1,*},
  Christian Schulz\textsuperscript{1}
}

\date{
  \small
  \textsuperscript{1}Heidelberg University, Heidelberg, Germany\\
  \textsuperscript{*}Corresponding author: \texttt{kenneth.langedal@informatik.uni-heidelberg.de}
}

\begin{document}

\maketitle

\begin{abstract}
  \noindent
  Community detection in complex networks is often framed as modularity maximization. Over two decades, research has split into two largely separate communities: classical combinatorial heuristics that use only graph structure, and deep graph neural networks (GNNs) that include node attributes through continuous modularity relaxations. Because each community mostly tests against methods from its own paradigm, key trade-offs in solution quality, ground-truth recovery, scalability, and parameter sensitivity remain unclear. Here we benchmark 17 representative clustering algorithms from seven paradigms across attributed real-world networks, topology benchmarks with up to 3.3 billion edges, and synthetic graphs with controlled noise. Across three protocols covering default parameters, hardware acceleration, and hyperparameter tuning, we find that classical heuristics (\textsc{VieClus} and \textsc{Leiden}) lead in pure modularity and scalability without tuning. Conversely, GNNs recover ground-truth communities better when informative node attributes exist, but require careful tuning and large GPU memory.
\end{abstract}

\section{Introduction}\label{sec:introduction}
Graphs are widely used to model complex systems across the natural sciences, social sciences, and engineering. In these graph models, vertices represent entities and edges capture interactions between them, such as in social networks, communication infrastructure, biological systems, and information networks. A common property of real-world graphs is \emph{community structure}, where vertices form groups with dense internal connections and sparser links to the rest of the network.

Finding these groups, known as \emph{graph clustering} or \emph{community detection}, is a fundamental task in graph analysis. Applications range from social analysis and fraud detection~\cite{Akoglu2015} to bioinformatics~\cite{Cai2011,Xu2002}, program optimization~\cite{Demme2012,McFarling89}, and epidemic modeling~\cite{Newman2003}. Beyond specific applications, community structure highlights the main patterns of a network, such as densely connected subgraphs, boundary vertices, and interactions between groups. Because no single clustering method performs best on all network types~\cite{Peel2016}, new algorithms and comparative benchmarks remain active areas of research.

Most community detection methods treat clustering as an optimization problem over vertex partitions, assigning a quality score to each candidate solution. Many quality measures have been proposed, including coverage, performance~\cite{Gaertler2005}, inter-cluster conductance~\cite{kannan2004clusterings}, surprise~\cite{arnau2004iterative}, the Weighted Community Cluster (WCC) triangle objective~\cite{wcc2012,scd2014}, the information-theoretic Map Equation~\cite{infomap2008,infoflow2019,neuromap2024}, and modularity~\cite{girvan2002,Newman2006}. Among these objectives, \emph{modularity} is the most widely adopted in both theory and practice~\cite{dimacschallengegraphpartandcluster,Li2024}. It measures the fraction of edges inside communities compared to the expected fraction in a random graph with the same vertex degrees. This work therefore focuses on modularity-based methods, while also including widely used random-walk baselines.

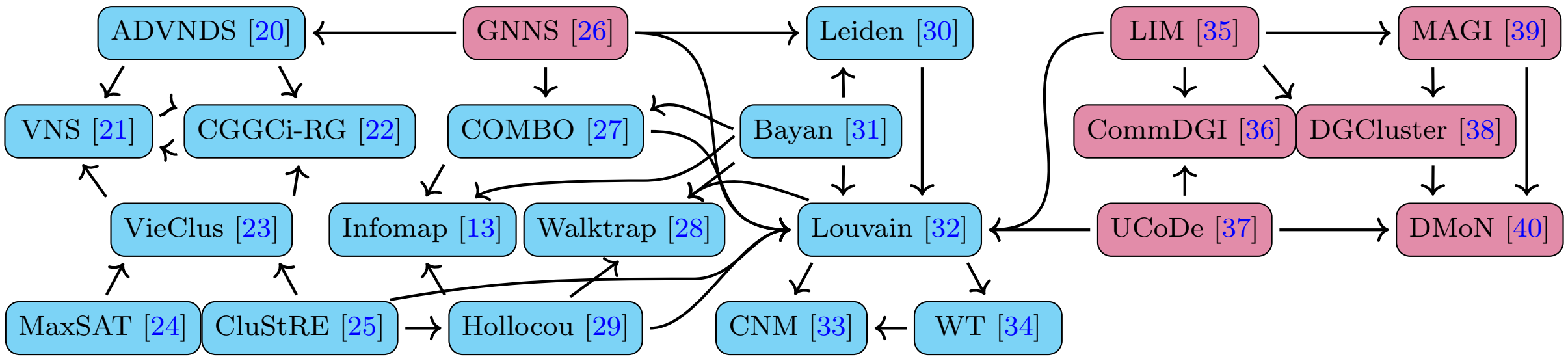
\begin{figure*}[tbp]
    \centering
    \begin{tikzpicture}[
            paper/.style={
                    draw,
                    rectangle,
                    rounded corners,
                    align=left,
                    font=\scriptsize,
                    minimum width=1.5cm,
                    minimum height=0.5cm
                },
            cite/.style={
                    ->,
                    thick,
                    shorten >=2pt,
                    shorten <=2pt
                },
            ae/.style={
                    fill=cyan!45
                },
            ml/.style={
                    fill=purple!45
                },
            node distance=0.3cm
        ]

        \node[paper, ae] (advnds) at (1, 5) {ADVNDS~\cite{advnds2019}};
        \node[paper, ae] (vns) at (-0.25, 4) {VNS~\cite{vns2012}};
        \node[paper, ae] (cggci) at (2, 4) {CGGCi-RG~\cite{cggci_rg2012}};
        \node[paper, ae] (vieclus) at (1, 3) {VieClus~\cite{vieclus2018}};
        \node[paper, ae] (maxsat) at (0, 2) {MaxSAT~\cite{maxsat2025}};
        \node[paper, ae] (clustre) at (2, 2) {CluStRE~\cite{clustre2025}};
        \node[paper, ml] (gnns) at (4.5, 5) {GNNS~\cite{gnns2022}};
        \node[paper, ae] (combo) at (4.5, 4) {COMBO~\cite{combo2014}};
        \node[paper, ae] (infomap) at (3.25, 3) {Infomap~\cite{infomap2008}};
        \node[paper, ae] (walktrap) at (5.3, 3) {Walktrap~\cite{walktrap2005}};
        \node[paper, ae] (hollocou) at (4.5, 2) {Hollocou~\cite{hollocou2017}};
        \node[paper, ae] (leiden) at (8, 5) {Leiden~\cite{leiden2019}};
        \node[paper, ae] (bayan) at (7.3, 4) {Bayan~\cite{bayan2024}};
        \node[paper, ae] (louvain) at (8, 3) {Louvain~\cite{louvain2008}};
        \node[paper, ae] (cnm) at (7, 2) {CNM~\cite{cnm2004}};
        \node[paper, ae] (wt) at (9, 2) {WT~\cite{wt2007}};
        \node[paper, ml] (lim) at (11, 5) {LIM~\cite{lim2025}};
        \node[paper, ml] (commdgi) at (11, 4) {CommDGI~\cite{commdgi2020}};
        \node[paper, ml] (ucode) at (11, 3) {UCoDe~\cite{ucode2023}};
        \node[paper, ml] (dgcluster) at (13.25, 4) {DGCluster~\cite{dgcluster2024}};
        \node[paper, ml] (magi) at (14, 5) {MAGI~\cite{magi2024}};
        \node[paper, ml] (dmon) at (14, 3) {DMoN~\cite{dmon2023}};

        \draw[cite] (gnns.east) to[out=0, in=180, looseness=1.4] (louvain.west);
        \draw[cite] (gnns.west) to (advnds.east);
        \draw[cite] (gnns.east) to (leiden.west);
        \draw[cite] (gnns.south) to (combo.north);

        \draw[cite] (combo.east) to[out=0, in=180, looseness=1.5] (louvain.west);
        \draw[cite] (combo.south west) to (infomap.north);

        \draw[cite] (leiden.-40) to (louvain.40);

        \draw[cite] (bayan.west) to[out=160, in=30] (combo.10);
        \draw[cite] (bayan.-50) to (louvain.150);
        \draw[cite] (bayan.50) to (leiden.-150);
        \draw[cite] (bayan.south west) to (walktrap.25);
        \draw[cite] (bayan.west) to[out=220, in=0] (5.5, 3.5) to[out=180, in=40, looseness=0.5] (infomap.30);

        \draw[cite] (louvain.160) to[out=160, in=40] (walktrap.25);

        \draw[cite] (hollocou.east) to[out=0, in=180, looseness=0.8] (louvain.west);
        \draw[cite] (hollocou.55) to (walktrap.south);
        \draw[cite] (hollocou.north west) to (infomap.south);

        \draw[cite] (ucode.west) to (louvain.east);
        \draw[cite] (ucode.north) to (commdgi.south);
        \draw[cite] (ucode.east) to (dmon.west);

        \draw[cite] (lim.west) to[out=180, in=0, looseness=1.5] (louvain.east);
        \draw[cite] (lim.south) to (commdgi.north);
        \draw[cite] (lim.east) to (magi.west);
        \draw[cite] (lim.south east) to (dgcluster.north west);

        \draw[cite] (magi.-150) to (dgcluster.45);
        \draw[cite] (magi.-30) to (dmon.30);

        \draw[cite] (dgcluster.-45) to (dmon.150);

        \draw[cite] (clustre.18) to[out=10, in=180] (6.0, 2.5) to[out=0, in=180] (louvain.west);
        \draw[cite] (clustre.north) to (vieclus.-20);
        \draw[cite] (clustre.east) to (hollocou.west);

        \draw[cite] (louvain.-160) to (cnm.north);
        \draw[cite] (louvain.-20) to (wt.north);

        \draw[cite] (wt.west) to (cnm.east);

        \draw[cite] (maxsat.north) to (vieclus.-160);

        \draw[cite] (vieclus.north east) to (cggci.south);
        \draw[cite] (vieclus.north west) to (vns.south);

        \draw[cite] (advnds.-20) to (cggci.north);
        \draw[cite] (advnds.-160) to (vns.50);

        \draw[cite] (vns.10) to[out=20, in=160] (cggci.170);

        \draw[cite] (cggci.190) to[out=200, in=-20] (vns.-10);

    \end{tikzpicture}

    \caption{Experimental comparison graph across all 22 surveyed community detection papers. Each directed edge $(u \to v)$ indicates that the paper introducing algorithm $u$ evaluated against algorithm $v$ as a baseline. Node colors distinguish classical combinatorial and flow-based algorithms (cyan) from continuous and learning-based methods (purple), illustrating the clear separation between the two research communities (bridged primarily through \textsc{Louvain} and the topology-only continuous optimizer \textsc{GNNS}).}
    \Description{Directed graph showing baseline comparisons across 22 community detection papers, highlighting the separation between classical methods and learning-based methods.}
    \label{fig:comparisons}
\end{figure*}

Modularity-based algorithms fall into two broad categories. \emph{Classical} methods rely on discrete optimization heuristics driven only by graph topology and a well-defined objective function. In contrast, \emph{learning-based} methods build modularity into deep learning pipelines, most often through GNNs, and combine node attributes with graph structure through learned feature representations. While node features can provide valuable extra signal, learning-based pipelines also add training complexity, additional hyperparameters, and higher compute and memory requirements~\cite{neuromap2024,Wani2024}.

Despite active research in both communities, experimental comparisons between them remain fragmented. As illustrated in Figure~\ref{fig:comparisons}, papers introducing new algorithms rarely compare against methods from the other paradigm, with the 2008 \textsc{Louvain} algorithm~\cite{louvain2008} serving as one of the few shared baselines. Existing review articles also tend to focus either on classical heuristics~\cite{survey2023}, general clustering limitations~\cite{Wani2024}, or deep learning methods~\cite{Liu2020,Jin2023,Messias2025}. Li et al.~\cite{Li2024} compare classical and deep learning approaches, but restrict their experiments to Python packages, leaving out state-of-the-art C++ metaheuristics, streaming solvers, and recent GNN architectures. Even within the classical literature, perceptions can differ across subfields: for instance, Aref et al.~\cite{survey2023} note that simple heuristics often miss global modularity optima, whereas Ans{\'o}tegui et al.~\cite{maxsat2025} show that the memetic algorithm \textsc{VieClus}~\cite{vieclus2018} routinely finds provably optimal partitions on small and medium-sized networks.

Here we bridge this divide with a large-scale experimental benchmark of 17 representative community detection algorithms across seven optimization paradigms. We integrate all 17 solvers into an open-source benchmarking framework with standardized input/output formats, consistent timing and memory tracking, and an interactive companion website (see Code Availability). We evaluate all methods across three standardized protocols covering out-of-the-box defaults (Protocol~A), multi-core CPU and GPU hardware scaling (Protocol~S), and Bayesian hyperparameter tuning (Protocol~B). Using attributed real-world networks, topology-only benchmarks with up to 3.3 billion edges, and synthetic graphs with controlled structural and feature noise, our study clarifies when classical combinatorial heuristics suffice and when learning-based GNNs offer a genuine advantage.

\section{Results}\label{sec:results}\label{sec:experiments}

\begin{table}[tbp]
    \caption{Overview of surveyed community detection methods and software characteristics. The upper block lists the 17 methods integrated into our unified benchmarking framework, while the lower block lists surveyed methods whose implementations are unavailable or not evaluated. \textit{Code} reflects original software maturity prior to our integration ($\star\star$: production/package release with standard I/O, $\star$: research prototype adapted into our harness, $\times$: unreleased/unavailable). \textit{Parallel} indicates multi-threading or GPU support in the evaluated implementation. \textit{Fixed $k$} denotes whether a target cluster count ($\checkmark$) or maximum cluster capacity ($\dagger$) must be specified in advance. \textit{Features} indicates utilization of node attributes, and \textit{Py} indicates availability in standard Python package repositories. A double dagger ($\ddagger$) denotes exact solvers.}
    \label{tab:comp}
    \vspace{0.5em}
    \centering
    \begin{tabular*}{\textwidth}{@{\extracolsep{\fill}}lccccccc}
        \toprule
        Method & Year & Code & Source & Parallel & Fixed $k$ & Features & Py \\
        \midrule
        \multicolumn{8}{@{}l}{\textit{\textbf{Benchmarked Methods (Integrated into Framework)}}} \\
        \textsc{CNM}~\cite{cnm2004}                & 2004 & $\star\star$ & \cite{cdlib2019}     & --         & --         & --         & \checkmark \\
        \textsc{Walktrap}~\cite{walktrap2005}      & 2005 & $\star\star$ & \cite{igraph2006}    & --         & --         & --         & \checkmark \\
        \textsc{Louvain}~\cite{louvain2008}        & 2008 & $\star\star$ & \cite{igraph2006}    & --         & --         & --         & \checkmark \\
        \textsc{Infomap}~\cite{infomap2008}        & 2008 & $\star\star$ & \cite{igraph2006}    & --         & --         & --         & \checkmark \\
        \textsc{COMBO}~\cite{combo2014}            & 2014 & $\star\star$ & \cite{comboRepo}     & --         & --         & --         & \checkmark \\
        \textsc{Hollocou}~\cite{hollocou2017}      & 2017 & $\star\star$ & \cite{hollocouRepo}  & --         & --         & --         & --         \\
        \textsc{VieClus}~\cite{vieclus2018}        & 2018 & $\star\star$ & \cite{vieclusRepo}   & \checkmark & --         & --         & \checkmark \\
        \textsc{Leiden}~\cite{leiden2019}          & 2019 & $\star\star$ & \cite{igraph2006}    & --         & --         & --         & \checkmark \\
        \textsc{CommDGI}~\cite{commdgi2020}        & 2020 & $\star$      & \cite{commdgiRepo}   & \checkmark & \checkmark & \checkmark & --         \\
        \textsc{GNNS}~\cite{gnns2022}              & 2022 & $\star$      & \cite{gnnsRepo}      & \checkmark & $\dagger$  & --         & --         \\
        \textsc{DMoN}~\cite{dmon2023}              & 2023 & $\star$      & \cite{dmonRepo}      & \checkmark & $\dagger$  & \checkmark & --         \\
        \textsc{UCoDe}~\cite{ucode2023}            & 2023 & $\star$      & \cite{ucodeRepo}     & \checkmark & $\dagger$  & \checkmark & --         \\
        \textsc{DGCluster}~\cite{dgcluster2024}    & 2024 & $\star$      & \cite{dgclusterRepo} & \checkmark & --         & \checkmark & --         \\
        \textsc{MAGI}~\cite{magi2024}              & 2024 & $\star$      & \cite{magiRepo}      & \checkmark & \checkmark & \checkmark & --         \\
        \textsc{Bayan}$^\ddagger$~\cite{bayan2024} & 2024 & $\star\star$ & \cite{bayanRepo}     & --         & --         & --         & \checkmark \\
        \textsc{CluStRE}~\cite{clustre2025}        & 2025 & $\star\star$ & \cite{clustreRepo}   & --         & --         & --         & --         \\
        \textsc{LIM}~\cite{lim2025}                & 2025 & $\star$      & \cite{limRepo}       & \checkmark & --         & \checkmark & --         \\
        \midrule
        \multicolumn{8}{@{}l}{\textit{\textbf{Surveyed Literature Baselines (Unavailable / Not Benchmarked)}}} \\
        \textsc{WT}~\cite{wt2007}                  & 2007 & $\times$     &                      & --         & --         & --         & --         \\
        \textsc{CGGCi-RG}~\cite{cggci_rg2012}      & 2012 & $\times$     &                      & --         & --         & --         & --         \\
        \textsc{VNS}~\cite{vns2012}                & 2012 & $\times$     &                      & --         & --         & --         & --         \\
        \textsc{ADVNDS}~\cite{advnds2019}          & 2019 & $\times$     &                      & --         & --         & --         & --         \\
        \textsc{MaxSAT}$^\ddagger$~\cite{maxsat2025} & 2025 & $\times$   &                      & --         & --         & --         & --         \\
        \bottomrule
    \end{tabular*}
\end{table}

Table~\ref{tab:comp} summarizes the 17 community detection algorithms integrated into our benchmark alongside surveyed methods whose source code is unavailable. The evaluated solvers span seven optimization families (described in detail in Section~\ref{sec:methods}): (1)~greedy agglomeration and multilevel local search (\textsc{CNM}, \textsc{Louvain}, \textsc{Leiden}), (2)~random-walk and flow baselines (\textsc{Walktrap}, \textsc{Infomap}), (3)~metaheuristics and memetic search (\textsc{COMBO}, \textsc{VieClus}), (4)~streaming algorithms (\textsc{Hollocou}, \textsc{CluStRE}), (5)~exact integer programming (\textsc{Bayan}), (6)~continuous and differentiable modularity optimization (\textsc{DMoN}, \textsc{GNNS}, \textsc{DGCluster}, \textsc{LIM}), and (7)~contrastive and mutual-information GNN architectures (\textsc{CommDGI}, \textsc{UCoDe}, \textsc{MAGI}).

We evaluate these methods across three datasets: the attributed \textsc{Ground-Truth} suite ($N=10$ real-world networks with node features and known community labels, up to $61.9$~million edges), the topology-only \textsc{DIMACS} suite ($N=32$ graphs from the 10th DIMACS challenge, up to $3.3$~billion edges), and synthetic attributed graphs generated with the Attributed Degree-Corrected Stochastic Block Model (ADC-SBM)~\cite{adcsbm2022}. Each run has a wall-clock time limit of 1~hour and a host memory limit of 120~GiB (or 24~GiB VRAM on GPU). We measure topological clustering quality via modularity ($Q$) and ground-truth label agreement via Normalized Mutual Information (NMI) and the Adjusted Rand Index (ARI).

To compare algorithms across diverse graphs without distorting results through raw-score averages, we use the relative performance normalization of Dolan and Mor{\'e}~\cite{perf2002}. On each graph instance and quality metric, an algorithm's score is divided by the best score achieved by any method on that instance, giving a relative ratio $\tau \in [0, 1]$. Instead of plotting 17 overlapping cumulative step functions, we show a horizontal strip lane for each algorithm. Every solved instance appears as a marker at its ratio $\tau$ (with slight vertical jitter to separate overlapping points near $\tau = 1$), while unresolved instances due to time limits (TLE), memory limits (MLE), or runtime errors (ERR) appear as $\times$ markers in a separate \emph{Fail} band on the right. Algorithms whose markers cluster near $\tau = 1$ with few markers in the \emph{Fail} band achieve both high quality and broad scalability. Detailed per-instance results can be seen in Appendices~\ref{sec:memory}--\ref{sec:detailed-results} (Tables~\ref{tab:memory}--\ref{tab:mod_dimacs_large}).

\pgfplotsset{
cycle list/.define={my marks}{
every mark/.append style={solid,fill=\pgfkeysvalueof{/pgfplots/mark list fill}},mark=*\\
every mark/.append style={solid,fill=\pgfkeysvalueof{/pgfplots/mark list fill}},mark=square*\\
every mark/.append style={solid,fill=\pgfkeysvalueof{/pgfplots/mark list fill}},mark=triangle*\\
every mark/.append style={solid,fill=\pgfkeysvalueof{/pgfplots/mark list fill}},mark=diamond*\\
every mark/.append style={solid,fill=\pgfkeysvalueof{/pgfplots/mark list fill}},mark=halfcircle*\\
every mark/.append style={solid,fill=\pgfkeysvalueof{/pgfplots/mark list fill}, mark options={rotate=90}, scale=1.25},mark=halfsquare right*\\
every mark/.append style={solid,fill=\pgfkeysvalueof{/pgfplots/mark list fill}},mark=triangle*\\
every mark/.append style={solid,fill=\pgfkeysvalueof{/pgfplots/mark list fill}},mark=halfdiamond*\\
every mark/.append style={solid,fill=\pgfkeysvalueof{/pgfplots/mark list fill}},mark=10-pointed star\\
},
stripperf/.style={
        ymin=0.4, ymax=17.6,
        xmin=-0.03, xmax=1.17,
        axis lines=box,
        cycle list/Dark2,
        cycle multiindex* list={
                my marks\nextlist
                Dark2\nextlist
            },
        mark list fill={.!80!white},
        mark size=2.1pt,
        tick label style={font=\footnotesize},
        label style={font=\small},
        title style={font=\small\bfseries},
        ytick={1,2,3,4,5,6,7,8,9,10,11,12,13,14,15,16,17},
        yticklabels={
            \textsc{CommDGI},
            \textsc{UCoDe},
            \textsc{DMoN},
            \textsc{LIM},
            \textsc{MAGI},
            \textsc{DGCluster},
            \textsc{GNNS},
            \textsc{Bayan},
            \textsc{Hollocou},
            \textsc{CluStRE},
            \textsc{Walktrap},
            \textsc{Infomap},
            \textsc{CNM},
            \textsc{COMBO},
            \textsc{Louvain},
            \textsc{Leiden},
            \textsc{VieClus}
        },
        extra y ticks={1.5,2.5,3.5,4.5,5.5,6.5,8.5,9.5,10.5,11.5,12.5,13.5,14.5,15.5,16.5},
        extra y tick labels={},
        extra y tick style={grid=major, major grid style={gray!22, thin}},
        extra x ticks={0.5},
        extra x tick labels={},
        extra x tick style={grid=major, major grid style={black!45, dashed, thin}}
    }
}

\begin{figure*}[!ht]
    \centering
    \begin{tikzpicture}
        \begin{groupplot}[
                group style={
                        group size=2 by 1,
                        horizontal sep=0.45cm
                    },
                height=0.58\textwidth,
                width=0.47\textwidth,
                stripperf
            ]

            \nextgroupplot[
                xtick={0.0, 0.25, 0.5, 0.6667, 0.8333, 1.0, 1.10},
                xticklabels={$1$, $0.95$, $0.9$, $0.6$, $0.3$, $0$, \tiny Fail},
                xlabel={$\tau = Q_{\text{alg}} / Q_{\max}$},
                title={\textsc{Ground-Truth} Set ($N=10$)}
            ]
            \fill[gray!8] (axis cs:1.03,0.4) rectangle (axis cs:1.17,17.6);
            \draw[black!50, thin] (axis cs:1.03,0.4) -- (axis cs:1.03,17.6);
            \draw[black!60, semithick] (axis cs:-0.03,7.5) -- (axis cs:1.17,7.5);
            \foreach \alg in {vieclus,leiden,louvain,combo,cnm,infomap,walktrap,clustre_fast,hollocou,bayan,gnns,dgcluster,magi,lim,dmon,ucode,commdgi}{
                    \addplot+[only marks] table[x=u_\alg, y=y_\alg, col sep=comma] {data/prot_a_gt_modularity_strip.csv};
                    \label{\alg}
                }
            \foreach \alg in {vieclus,leiden,louvain,combo,cnm,infomap,walktrap,clustre_fast,hollocou,bayan,gnns,dgcluster,magi,lim,dmon,ucode,commdgi}{
                    \addplot[only marks, mark=x, mark size=2.0pt, draw=black!45] table[x=uf_\alg, y=yf_\alg, col sep=comma] {data/prot_a_gt_modularity_strip.csv};
                }

            \nextgroupplot[
                yticklabels=\empty,
                xtick={0.0, 0.25, 0.5, 0.6667, 0.8333, 1.0, 1.10},
                xticklabels={$1$, $0.95$, $0.9$, $0.6$, $0.3$, $0$, \tiny Fail},
                xlabel={$\tau = Q_{\text{alg}} / Q_{\max}$},
                title={\textsc{DIMACS} Set ($N=32$)}
            ]
            \fill[gray!8] (axis cs:1.03,0.4) rectangle (axis cs:1.17,17.6);
            \draw[black!50, thin] (axis cs:1.03,0.4) -- (axis cs:1.03,17.6);
            \draw[black!60, semithick] (axis cs:-0.03,7.5) -- (axis cs:1.17,7.5);
            \foreach \alg in {vieclus,leiden,louvain,combo,cnm,infomap,walktrap,clustre_fast,hollocou,bayan,gnns,dgcluster,magi,lim,dmon,ucode,commdgi}{
                    \addplot+[only marks] table[x=u_\alg, y=y_\alg, col sep=comma] {data/prot_a_dimacs_modularity_strip.csv};
                }
            \foreach \alg in {vieclus,leiden,louvain,combo,cnm,infomap,walktrap,clustre_fast,hollocou,bayan,gnns,dgcluster,magi,lim,dmon,ucode,commdgi}{
                    \addplot[only marks, mark=x, mark size=2.0pt, draw=black!45] table[x=uf_\alg, y=yf_\alg, col sep=comma] {data/prot_a_dimacs_modularity_strip.csv};
                }

        \end{groupplot}
    \end{tikzpicture}

    \caption{Modularity ($Q$) performance distributions under Protocol~A (out-of-the-box defaults, single-threaded CPU) on the \textsc{Ground-Truth} ($N=10$, left) and \textsc{DIMACS} ($N=32$, right) datasets across all 17 benchmarked algorithms (classical methods above the solid horizontal line, continuous and learning-based methods below). Colored markers show solved instances at their relative modularity ratio $\tau = Q_{\text{alg}} / Q_{\max}$ (with vertical jitter to separate overlapping points, and negative modularity scores clamped to $\tau = 0$), while gray $\times$ markers in the right-hand \emph{Fail} band indicate unresolved instances (TLE, MLE, or runtime error). The horizontal axis decreases from left ($\tau = 1$, best) to right ($\tau = 0$, followed by \emph{Fail}) on a two-zone piecewise-linear scale whose vertical dashed line at $\tau = 0.90$ magnifies the high-precision regime ($\tau \in [0.90, 1.0]$) relative to the tail ($\tau \in [0.0, 0.90]$).}
    \Description{Horizontal strip plots of Modularity relative performance on Ground-Truth and DIMACS datasets.}
    \label{fig:perf_quality}
\end{figure*}
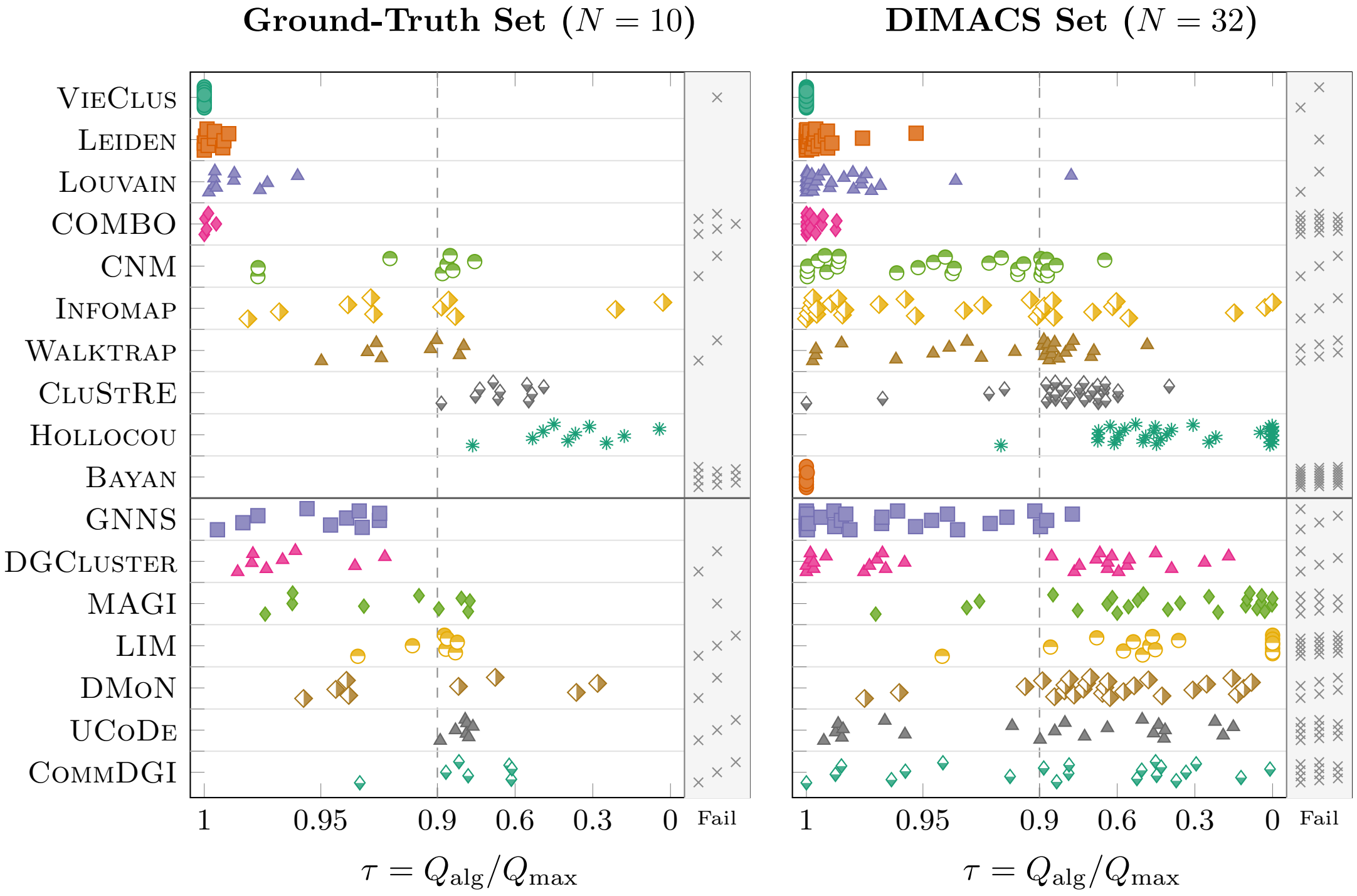

\begin{figure*}[!ht]
    \centering
    \begin{tikzpicture}
        \begin{groupplot}[
                group style={
                        group size=2 by 1,
                        horizontal sep=0.45cm
                    },
                height=0.58\textwidth,
                width=0.47\textwidth,
                stripperf
            ]

            \nextgroupplot[
                xtick={0.0, 0.1667, 0.3333, 0.5, 0.6471, 0.8235, 1.0, 1.10},
                xticklabels={$1$, $0.95$, $0.9$, $0.85$, $0.6$, $0.3$, $0$, \tiny Fail},
                xlabel={$\tau = \text{NMI}_{\text{alg}} / \text{NMI}_{\max}$},
                title={\textsc{Ground-Truth} -- NMI}
            ]
            \fill[gray!8] (axis cs:1.03,0.4) rectangle (axis cs:1.17,17.6);
            \draw[black!50, thin] (axis cs:1.03,0.4) -- (axis cs:1.03,17.6);
            \draw[black!60, semithick] (axis cs:-0.03,7.5) -- (axis cs:1.17,7.5);
            \foreach \alg in {vieclus,leiden,louvain,combo,cnm,infomap,walktrap,clustre_fast,hollocou,bayan,gnns,dgcluster,magi,lim,dmon,ucode,commdgi}{
                    \addplot+[only marks] table[x=u_\alg, y=y_\alg, col sep=comma] {data/prot_a_gt_nmi_strip.csv};
                }
            \foreach \alg in {vieclus,leiden,louvain,combo,cnm,infomap,walktrap,clustre_fast,hollocou,bayan,gnns,dgcluster,magi,lim,dmon,ucode,commdgi}{
                    \addplot[only marks, mark=x, mark size=2.0pt, draw=black!45] table[x=uf_\alg, y=yf_\alg, col sep=comma] {data/prot_a_gt_nmi_strip.csv};
                }

            \nextgroupplot[
                yticklabels=\empty,
                xtick={0.0, 0.25, 0.5, 0.6875, 0.875, 1.0, 1.10},
                xticklabels={$1$, $0.9$, $0.8$, $0.5$, $0.2$, $0$, \tiny Fail},
                xlabel={$\tau = \text{ARI}_{\text{alg}} / \text{ARI}_{\max}$},
                title={\textsc{Ground-Truth} -- ARI}
            ]
            \fill[gray!8] (axis cs:1.03,0.4) rectangle (axis cs:1.17,17.6);
            \draw[black!50, thin] (axis cs:1.03,0.4) -- (axis cs:1.03,17.6);
            \draw[black!60, semithick] (axis cs:-0.03,7.5) -- (axis cs:1.17,7.5);
            \foreach \alg in {vieclus,leiden,louvain,combo,cnm,infomap,walktrap,clustre_fast,hollocou,bayan,gnns,dgcluster,magi,lim,dmon,ucode,commdgi}{
                    \addplot+[only marks] table[x=u_\alg, y=y_\alg, col sep=comma] {data/prot_a_gt_ari_strip.csv};
                }
            \foreach \alg in {vieclus,leiden,louvain,combo,cnm,infomap,walktrap,clustre_fast,hollocou,bayan,gnns,dgcluster,magi,lim,dmon,ucode,commdgi}{
                    \addplot[only marks, mark=x, mark size=2.0pt, draw=black!45] table[x=uf_\alg, y=yf_\alg, col sep=comma] {data/prot_a_gt_ari_strip.csv};
                }

        \end{groupplot}
    \end{tikzpicture}

    \caption{Ground-truth community recovery distributions under Protocol~A on the \textsc{Ground-Truth} dataset ($N=10$), measured by Normalized Mutual Information (NMI, left) and Adjusted Rand Index (ARI, right) evaluated on each solver's highest-modularity partition across five trials. Colored markers denote solved instances at their relative recovery ratio $\tau$ (decreasing from $\tau = 1$ on the left to $\tau = 0$ on the right, with negative ARI clamped to $0$) on a two-zone piecewise-linear horizontal axis magnified above the vertical dashed line ($\tau = 0.85$ for NMI and $\tau = 0.80$ for ARI), and gray $\times$ markers in the right-hand \emph{Fail} band denote unresolved instances.}
    \Description{Horizontal strip plots of NMI and ARI relative performance on the Ground-Truth dataset.}
    \label{fig:perf_gt_recovery}
\end{figure*}
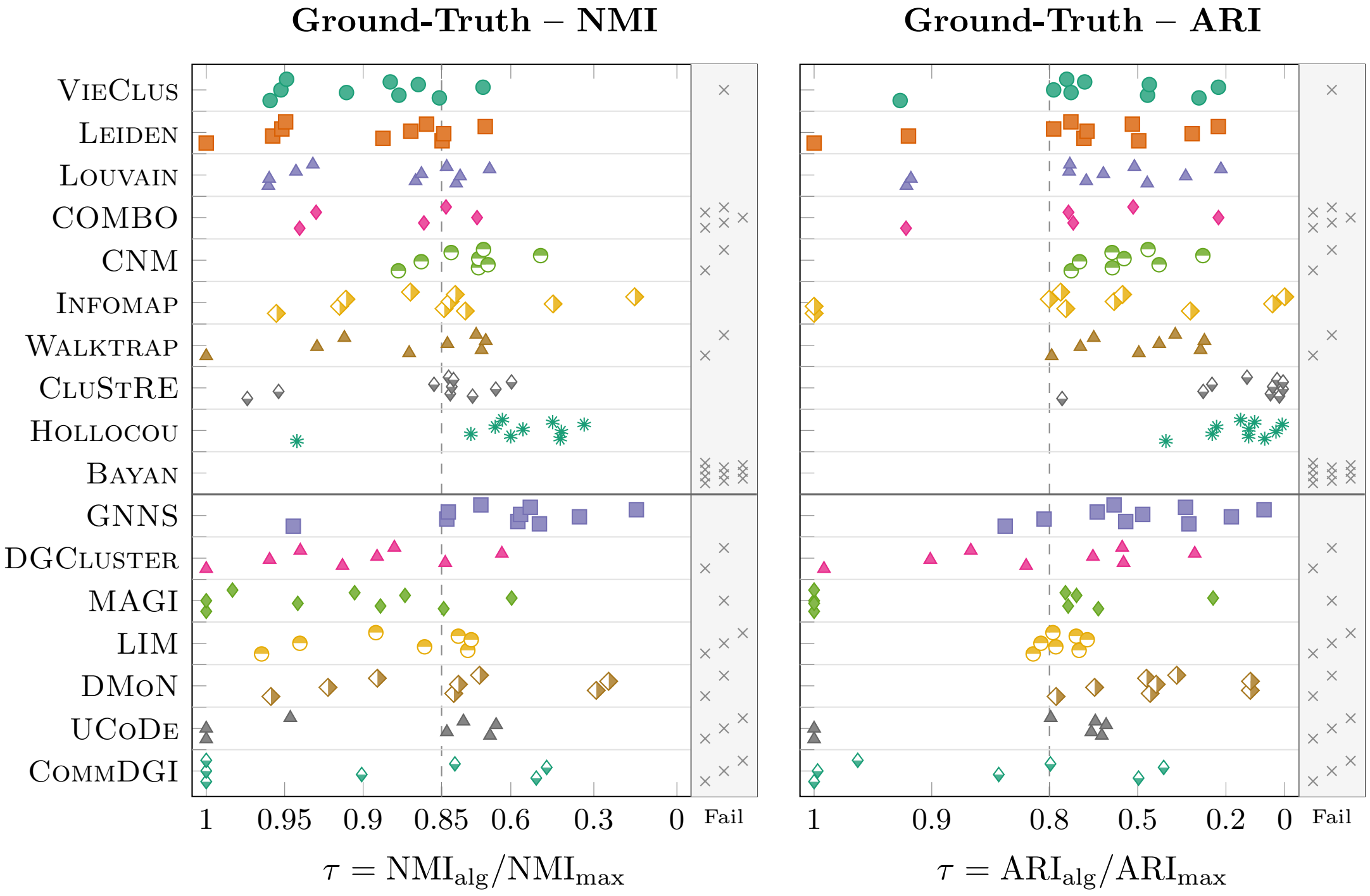

\subsection{State-of-the-Art Comparisons (Protocol~A)}

Figures~\ref{fig:perf_quality} and~\ref{fig:perf_gt_recovery} show the out-of-the-box Protocol~A performance distributions for modularity maximization and ground-truth community recovery (full per-instance tables are provided in Appendix~\ref{sec:detailed-results}, Tables~\ref{tab:mod_gt}--\ref{tab:mod_dimacs_large}). Across both the attributed \textsc{Ground-Truth} graphs and the topology-only \textsc{DIMACS} suite (Figure~\ref{fig:perf_quality}), classical modularity heuristics clearly lead in pure modularity maximization. \textsc{VieClus} reaches the highest modularity on every instance it completes ($\tau = 1.0$ on 9/10 \textsc{Ground-Truth} graphs and 30/32 \textsc{DIMACS} graphs), matching prior findings~\cite{vieclus2018,maxsat2025}. It fails only on the largest instances (\texttt{ogbn-products}, \texttt{uk-2002}, and \texttt{uk-2007-05}) due to time, memory, or 32-bit edge-index limits. \textsc{Leiden} and \textsc{Louvain} follow closely behind. In particular, \textsc{Leiden} solves all 10 \textsc{Ground-Truth} instances with $\tau \ge 0.989$ and 31/32 \textsc{DIMACS} instances with $\tau \ge 0.953$. Among continuous and learning-based methods, only \textsc{DGCluster} ($\tau \ge 0.922$ on 8/10 \textsc{Ground-Truth} graphs) and the topology-driven \textsc{GNNS} ($\tau \ge 0.924$ on 10/10 \textsc{Ground-Truth} graphs and 22/32 \textsc{DIMACS} graphs, out of 28/32 solved) approach the modularity of classical heuristics. In contrast, contrastive and deep GNN models score much lower in raw modularity, especially on the featureless \textsc{DIMACS} graphs where they rely on synthetic degree-profile and random node features (\texttt{ldp+rni}).

When we evaluate ground-truth community recovery on the \textsc{Ground-Truth} dataset (Figure~\ref{fig:perf_gt_recovery} and Appendix~\ref{sec:detailed-results}, Tables~\ref{tab:nmi_gt} and~\ref{tab:ari_gt}), the picture changes substantially. Here, attribute-aware learning-based methods compete closely with, and often beat, pure modularity maximizers. In NMI (Figure~\ref{fig:perf_gt_recovery}, left), \textsc{MAGI} has the strongest overall profile (mean NMI of $0.533$ across 9/10 solved instances, winning \texttt{amazon-computers} and \texttt{reddit}), while \textsc{CommDGI} achieves the highest NMI on three networks (\texttt{coauthor-cs}, \texttt{pubmed}, \texttt{coauthor-physics}), \textsc{UCoDe} leads on two (\texttt{cora}, \texttt{citeseer}), and \textsc{DGCluster}, \textsc{Walktrap}, and \textsc{Leiden} each lead on one (\texttt{amazon-photo}, \texttt{ogbn-arxiv}, and \texttt{ogbn-products}, respectively). Under chance-corrected ARI (Figure~\ref{fig:perf_gt_recovery}, right), the advantage of attribute-aware GNNs is even sharper: \textsc{MAGI} leads with a mean ARI of $0.422$ across 9/10 solved graphs (winning 4/10 instances, including $0.904$ on \texttt{reddit}), followed by \textsc{CommDGI} ($0.387$), \textsc{UCoDe} ($0.379$, winning \texttt{cora} and \texttt{citeseer}), \textsc{LIM} ($0.373$), and \textsc{DGCluster} ($0.349$), all outperforming \textsc{VieClus} and \textsc{Leiden} ($0.333$ mean ARI). Notably, this advantage is not simply because fixed-$k$ neural models receive the true number of classes $|C|$: the cluster-free neural methods \textsc{DGCluster} and \textsc{LIM}, which infer $k$ automatically without knowing $|C|$, also surpass classical topology-only heuristics in ARI and on several networks in NMI. Across the five stochastic trials per instance, classical multilevel heuristics show near-zero run-to-run variance ($\text{SD}_Q < 0.003$), whereas multi-loss and contrastive GNNs such as \textsc{CommDGI}, \textsc{DMoN}, and \textsc{UCoDe} exhibit substantial seed sensitivity (standard deviations up to $0.08$--$0.13$ in $Q$ and NMI). Overall, the divergence between Figure~\ref{fig:perf_quality} and Figure~\ref{fig:perf_gt_recovery} reflects a mismatch between topological modularity and semantic class labels: for example, on CiteSeer, the ground-truth class partition has a modularity of only $0.54$, whereas classical and neural modularity maximizers find partitions with modularity up to $0.89$. Comparing against a feature-only $k$-means baseline ($k = |C|$, bottom row of Tables~\ref{tab:nmi_gt} and~\ref{tab:ari_gt}) confirms that GNNs achieve their semantic gains through genuine graph--attribute fusion rather than raw attributes alone: feature-only $k$-means scores well below both classical heuristics and GNNs on nine of the ten networks (for instance, $\text{NMI} = 0.167$ and $\text{ARI} = 0.091$ on Cora). The lone exception is PubMed, where feature-only $k$-means ($\text{NMI} = 0.312$, $\text{ARI} = 0.280$) already surpasses every topology-only heuristic, explaining why attribute-aware GNNs achieve their largest semantic uplift on that graph.

The streaming algorithms \textsc{Hollocou} and \textsc{CluStRE} trade solution quality for high scalability. Both solve all 10 \textsc{Ground-Truth} and all 32 \textsc{DIMACS} graphs, including \texttt{uk-2007-05} ($3.3$~billion edges), with \textsc{CluStRE} consistently outperforming \textsc{Hollocou} in modularity, NMI, and ARI. At the opposite extreme, the exact solver \textsc{Bayan} terminates with optimal modularity on six of the eight smallest \textsc{DIMACS} networks (\texttt{karate}, \texttt{chesapeake}, \texttt{dolphins}, \texttt{lesmis}, \texttt{polbooks}, and \texttt{football}, $\tau = 1.000$), and also solves the disconnected network \texttt{netscience} ($Q = 0.960$, $\tau = 0.9996$) in $549$~s. On \texttt{adjnoun}, it reaches its one-hour budget ($3\,092.1$~s solver time) having already found the optimal partition ($Q = 0.313$, matching \textsc{VieClus} at full precision), though with a $23.6\%$ optimality gap. On \texttt{jazz} and all remaining medium-to-large graphs, its $\mathcal{O}(n^3)$ triangular constraint formulation exceeds the one-hour limit (\textsc{TLE}) or the 120~GiB memory limit (\textsc{MLE}). Across the eight small \textsc{DIMACS} graphs with known exact optima~\cite{bayan2024,maxsat2025} (at full precision), \textsc{VieClus} matches the optimum on 8/8, \textsc{Bayan} on 7/8, \textsc{Leiden} and \textsc{GNNS} on 6/8, \textsc{COMBO} on 5/8, \textsc{Louvain} and \textsc{DGCluster} on 2/8, and \textsc{Infomap} and \textsc{CommDGI} on 1/8.

\pgfplotsset{
cycle list/.define={my marks}{
every mark/.append style={solid,fill=\pgfkeysvalueof{/pgfplots/mark list fill}},mark=*\\
every mark/.append style={solid,fill=\pgfkeysvalueof{/pgfplots/mark list fill}},mark=square*\\
every mark/.append style={solid,fill=\pgfkeysvalueof{/pgfplots/mark list fill}},mark=triangle*\\
every mark/.append style={solid,fill=\pgfkeysvalueof{/pgfplots/mark list fill}},mark=diamond*\\
every mark/.append style={solid,fill=\pgfkeysvalueof{/pgfplots/mark list fill}},mark=halfcircle*\\
every mark/.append style={solid,fill=\pgfkeysvalueof{/pgfplots/mark list fill}, mark options={rotate=90}, scale=1.25},mark=halfsquare right*\\
every mark/.append style={solid,fill=\pgfkeysvalueof{/pgfplots/mark list fill}},mark=triangle*\\
every mark/.append style={solid,fill=\pgfkeysvalueof{/pgfplots/mark list fill}},mark=halfdiamond*\\
every mark/.append style={solid,fill=\pgfkeysvalueof{/pgfplots/mark list fill}},mark=10-pointed star\\
},
perf/.style={
        ymin=0, ymax=1,
        axis lines=middle,
        axis x line*=bottom,
        axis y line*=left,
        cycle list/Dark2,
        cycle multiindex* list={
                my marks\nextlist
                Dark2\nextlist
                linestyles\nextlist
            },
        mark list fill={.!75!white},
        tick label style={font=\footnotesize},
        x axis line style={-},
        y axis line style={-}
    }
}

\subsection{Quality--Efficiency Trade-offs and Hardware Scaling (Protocol~S)}

\begin{figure*}[!ht]
    \centering
    \begin{tikzpicture}
        \begin{groupplot}[
                group style={
                        group size=2 by 1,
                        horizontal sep=0.45cm
                    },
                height=0.58\textwidth,
                width=0.47\textwidth,
                stripperf
            ]

            \nextgroupplot[
                xtick={0.0699, 0.3495, 0.6291, 0.7800, 0.9865, 1.10},
                xticklabels={$1\text{ ms}$, $0.1\text{ s}$, $10\text{ s}$, $2\text{ m}$, $1\text{ h}$, \tiny Fail},
                extra x ticks={0.9865},
                extra x tick labels={},
                extra x tick style={grid=major, major grid style={black!45, dashed, thin}},
                xlabel={Wall-clock execution time ($T$)},
                title={Runtime \& Speedup (\textsc{Ground-Truth})}
            ]
            \fill[gray!8] (axis cs:1.03,0.4) rectangle (axis cs:1.17,17.6);
            \draw[black!50, thin] (axis cs:1.03,0.4) -- (axis cs:1.03,17.6);
            \draw[black!60, semithick] (axis cs:-0.03,7.5) -- (axis cs:1.17,7.5);

            \foreach \alg in {vieclus,leiden,louvain,combo,cnm,infomap,walktrap,clustre_fast,hollocou,bayan,gnns,dgcluster,magi,lim,dmon,ucode,commdgi}{
                    \addplot+[only marks, mark size=1.5pt, opacity=0.38] table[x=u_\alg, y=y_\alg, col sep=comma] {data/prot_s_fig4_runtime.csv};
                }
            \foreach \alg in {vieclus,leiden,louvain,combo,cnm,infomap,walktrap,clustre_fast,hollocou,bayan,gnns,dgcluster,magi,lim,dmon,ucode,commdgi}{
                    \addplot[only marks, mark=x, mark size=1.8pt, draw=black!40] table[x=uf_\alg, y=yf_\alg, col sep=comma] {data/prot_s_fig4_runtime.csv};
                }

            \draw[-{Stealth[length=4pt,width=3.5pt]}, thick, draw=black!75] (axis cs:0.7710,7) -- (axis cs:0.5591,7);
            \draw[-{Stealth[length=4pt,width=3.5pt]}, thick, draw=black!75] (axis cs:0.8382,6) -- (axis cs:0.6170,6);
            \draw[-{Stealth[length=4pt,width=3.5pt]}, thick, draw=black!75] (axis cs:0.9485,5) -- (axis cs:0.9059,5);
            \draw[-{Stealth[length=4pt,width=3.5pt]}, thick, draw=black!75] (axis cs:0.9000,4) -- (axis cs:0.5945,4);
            \draw[-{Stealth[length=4pt,width=3.5pt]}, thick, draw=black!75] (axis cs:0.8903,3) -- (axis cs:0.7416,3);
            \draw[-{Stealth[length=4pt,width=3.5pt]}, thick, draw=black!75] (axis cs:0.9062,2) -- (axis cs:0.6151,2);
            \draw[-{Stealth[length=4pt,width=3.5pt]}, thick, draw=black!75] (axis cs:0.9132,1) -- (axis cs:0.6359,1);

            \addplot[only marks, mark=*, mark size=2.5pt, draw=black!85, fill=white] table[x=u_1t, y=y, col sep=comma] {data/prot_s_fig4_traj.csv};
            \addplot[only marks, mark=triangle*, mark size=2.9pt, draw=black!85, fill=cyan!75!blue] table[x=u_32t, y=y, col sep=comma] {data/prot_s_fig4_traj.csv};
            \addplot[only marks, mark=diamond*, mark size=3.0pt, draw=black!85, fill=orange!90!red] table[x=u_gpu, y=y, col sep=comma] {data/prot_s_fig4_traj.csv};

            \nextgroupplot[
                yticklabels=\empty,
                xtick={0.1089, 0.3266, 0.5400, 0.8200, 0.9640, 1.10},
                xticklabels={$+0.20$, $+0.10$, $+0.002$, $0$, $-0.02$\hspace{9pt}, \hspace{4pt}\tiny MLE},
                extra x ticks={0.5400, 0.8200},
                extra x tick labels={},
                extra x tick style={grid=major, major grid style={black!45, dashed, thin}},
                xlabel={Modularity gain $\Delta Q = Q_{\text{accel}} - Q_{1\text{T}}$},
                title={Compute Quality Uplift ($\Delta Q$)}
            ]
            \fill[gray!8] (axis cs:1.03,0.4) rectangle (axis cs:1.17,17.6);
            \draw[black!50, thin] (axis cs:1.03,0.4) -- (axis cs:1.03,17.6);
            \fill[gray!6] (axis cs:-0.03,7.5) rectangle (axis cs:1.03,16.5);
            \node[font=\scriptsize\itshape, text=black!55, align=center] at (axis cs:0.50,12.0) {Single-threaded classical wrappers\\(1 CPU thread only)};
            \draw[black!60, semithick] (axis cs:-0.03,7.5) -- (axis cs:1.17,7.5);
            \draw[black!40, thin] (axis cs:-0.03,16.5) -- (axis cs:1.17,16.5);

            \foreach \alg in {vieclus,gnns,dgcluster,magi,lim,dmon,ucode,commdgi}{
                    \addplot[only marks, mark=triangle*, mark size=2.5pt, draw=black!75, fill=cyan!75!blue] table[x=u32_\alg, y=y32_\alg, col sep=comma] {data/prot_s_fig4_uplift.csv};
                    \addplot[only marks, mark=diamond*, mark size=2.6pt, draw=black!75, fill=orange!90!red] table[x=ugpu_\alg, y=ygpu_\alg, col sep=comma] {data/prot_s_fig4_uplift.csv};
                    \addplot[only marks, mark=triangle*, mark size=2.3pt, draw=cyan!60!black, fill=cyan!35] table[x=uf32_\alg, y=yf32_\alg, col sep=comma] {data/prot_s_fig4_uplift.csv};
                    \addplot[only marks, mark=diamond*, mark size=2.4pt, draw=orange!70!black, fill=orange!45] table[x=ufgpu_\alg, y=yfgpu_\alg, col sep=comma] {data/prot_s_fig4_uplift.csv};
                }

        \end{groupplot}
    \end{tikzpicture}

    \vspace{0.3em}
    {\scriptsize
    \textbf{Hardware:} \quad
    \tikz[baseline=-0.5ex]\draw[black!85, fill=white, thick] (0,0) circle (2.2pt);~1T CPU (Protocol~A) \quad
    \tikz[baseline=-0.5ex]\draw[black!85, fill=cyan!75!blue] (0,2.5pt) -- (2.5pt,-2.0pt) -- (-2.5pt,-2.0pt) -- cycle;~32T CPU (Protocol~S) \quad
    \tikz[baseline=-0.5ex]\draw[black!85, fill=orange!90!red] (0,-2.8pt) -- (2.5pt,0) -- (0,2.8pt) -- (-2.5pt,0) -- cycle;~32T + RTX~4090 GPU (Protocol~S) \quad
    \tikz[baseline=-0.5ex]\node[inner sep=0pt, font=\scriptsize, text=black!65] {$\times$};~1T Fail
    }

    \caption{Runtime efficiency and hardware scaling across all 17 benchmarked algorithms (classical methods above the solid line, continuous and learning-based methods below). \textbf{Left:} Logarithmic wall-clock execution time ($T$) distributions on the \textsc{Ground-Truth} dataset ($N=10$). Faint markers show individual solved instances under 1T~CPU (Protocol~A), while bold arrows trace geometric-mean runtime reductions from 1T~CPU ($\circ$) to 32T~CPU ($\blacktriangle$) and RTX~4090 GPU ($\blacklozenge$) across commonly solved instances. \textbf{Right:} Modularity uplift $\Delta Q = Q_{\text{accel}} - Q_{1\text{T}}$ on compute-bound instances (where 1T~CPU truncated training epochs at the 1-hour limit, or for \textsc{VieClus} anytime evolutionary refinement), plotted on a three-zone piecewise-linear horizontal axis (decreasing from left, best uplift, to right, followed by \emph{MLE}) with vertical dashed lines separating the epoch-rescue regime ($\Delta Q \in [+0.002, +0.25]$), the fine-tuning regime ($\Delta Q \in [0, +0.002]$), and $\Delta Q < 0$. Markers in the right-hand \emph{MLE} band denote instances that solved on 1T~CPU (120~GiB RAM) but exhausted memory under 32-process MPI (\textsc{VieClus}) or the 24~GiB GPU VRAM ceiling.}
    \Description{Two-panel horizontal lane plot showing wall-clock runtime and speedup trajectories on the left, and modularity gains from 32-thread CPU and GPU scaling on compute-bound instances on the right.}
    \label{fig:efficiency}
\end{figure*}
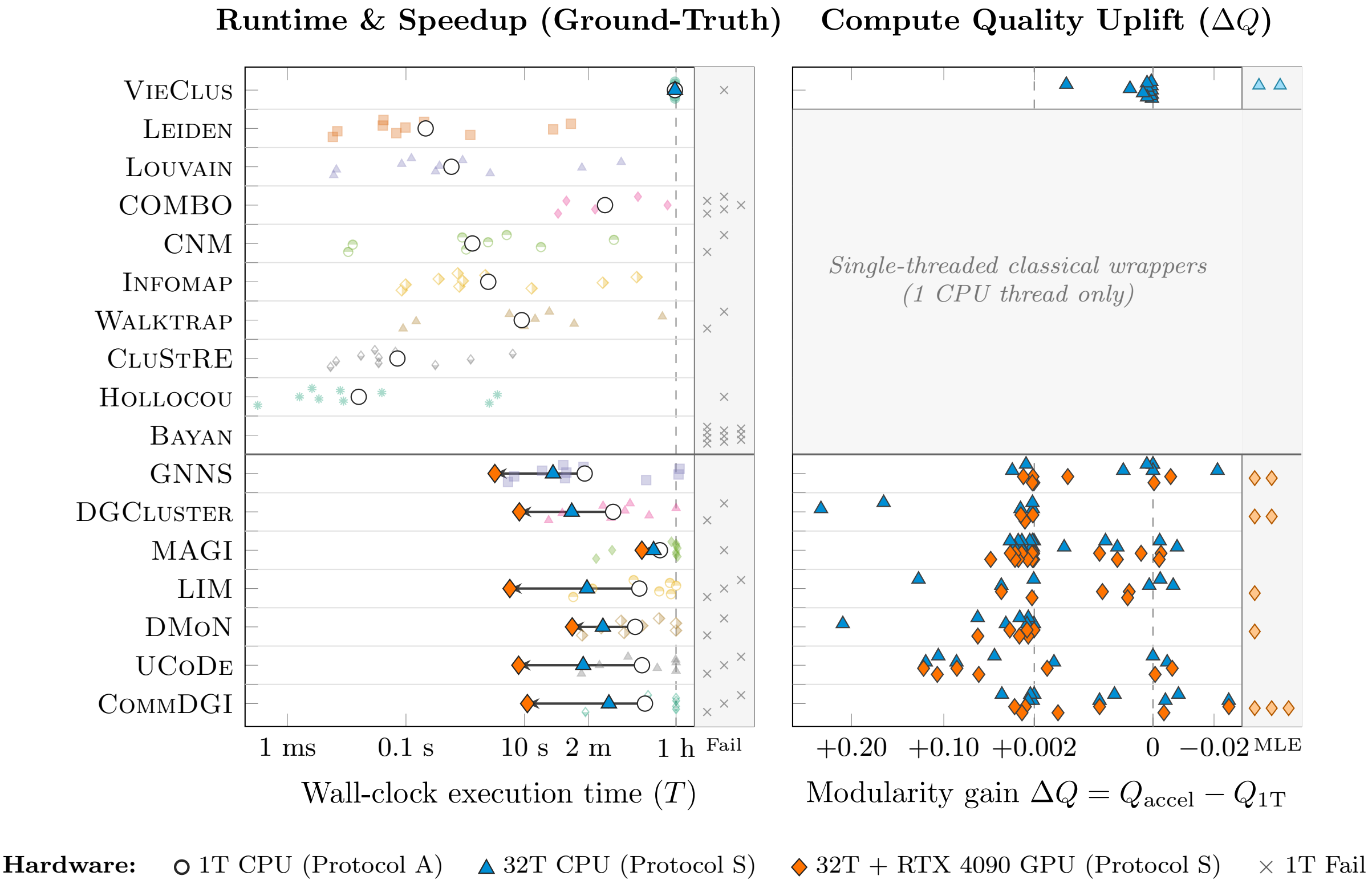

Figure~\ref{fig:efficiency} (left) shows the wall-clock runtime distributions on the \textsc{Ground-Truth} dataset under Protocol~A ($p=1$) together with the average speedups gained from multi-core CPU ($p=32$) and GPU acceleration under Protocol~S. Across both the \textsc{Ground-Truth} and \textsc{DIMACS} suites, runtime per edge ($\mu\text{s}/m$) spans six orders of magnitude. Streaming algorithms (\textsc{Hollocou} at $0.04$--$0.05\,\mu\text{s}/m$ and \textsc{CluStRE} at $0.26$--$0.64\,\mu\text{s}/m$) are the fastest, finishing most graphs in milliseconds to seconds. Multilevel local-moving heuristics (\textsc{Leiden} at $0.78$--$0.85\,\mu\text{s}/m$ and \textsc{Louvain} at $1.74$--$2.12\,\mu\text{s}/m$) offer the best balance between speed and quality: they reach near-optimal modularity in milliseconds to seconds, whereas the memetic solver \textsc{VieClus} runs for its full configured 1-hour anytime budget to iteratively refine partitions. Among continuous and learning-based methods, the sparse matrix-free \textsc{GNNS} ($375\,\mu\text{s}/m$ on \textsc{Ground-Truth}) is $12\times$--$70\times$ faster than deep neural architectures ($4\,300$--$26\,400\,\mu\text{s}/m$) on attributed graphs (and $\sim 2\times$ faster than \textsc{MAGI} and \textsc{DGCluster} on \textsc{DIMACS}), as deep models spend substantial time in multi-epoch gradient training.

Peak memory usage shows an equally clear divide between paradigms (see Appendix~\ref{sec:memory}, Table~\ref{tab:memory}). Streaming methods process edges in a single pass with minimal state and need only $1.1$~GiB on \texttt{ogbn-products} ($61.9$~M edges), while \textsc{Leiden} and \textsc{Louvain} use $12.1$~GiB. In contrast, GNNs store high-dimensional node embeddings and intermediate activations, requiring $13$--$44$~GiB on medium and large graphs. Even worse, methods that build dense $\mathcal{O}(n^2)$ modularity or similarity matrices in RAM, specifically \textsc{LIM}, \textsc{UCoDe}, \textsc{CommDGI}, and the Python setup phase of \textsc{Bayan}, try to allocate $214$~GiB on \texttt{ogbn-arxiv} ($n = 169\,343$) and over $41$~TiB on \texttt{ogbn-products}. These runs immediately fail with memory limit exceeded (\textsc{MLE}).

To measure how parallel hardware affects runtime and quality, \textbf{Protocol~S} runs the parallel and learning-based solvers under identical cluster budgets $k$ to Protocol~A on a 16-core (32-thread) Intel Xeon w5-3435X CPU ($p = 32$, \texttt{device=cpu}) and with an NVIDIA RTX~4090 GPU ($p = 32$, \texttt{device=cuda}). Full per-instance runtimes are listed in Appendix~\ref{sec:par-seq} (Table~\ref{tab:par-seq}). Note that the single-threaded classification in Figure~\ref{fig:efficiency} reflects the evaluated reference wrappers (such as \texttt{igraph} and \texttt{cdlib}), whereas specialized parallel implementations of several classical algorithms also exist (including \texttt{NetworKit}, \texttt{GVE-Leiden}, \texttt{cuGraph}, OpenMP \textsc{Infomap}, and multi-threaded \textsc{Gurobi}). Scaling from 1 to 32 CPU threads (Figure~\ref{fig:efficiency}, left, cyan triangles) gives geometric-mean wall-clock speedups of $9.8\times$ for \textsc{UCoDe}, $7.6\times$ for \textsc{LIM}, $5.0\times$ for \textsc{DGCluster}, $4.1\times$ for \textsc{CommDGI}, $3.5\times$ for \textsc{DMoN}, $3.4\times$ for \textsc{GNNS}, and $1.3\times$ for \textsc{MAGI} across commonly solved networks. Moving training to the RTX~4090 GPU (orange diamonds) yields much larger geometric-mean wall-clock speedups over 1T~CPU: $153\times$ for \textsc{LIM} (reducing \texttt{coauthor-physics} from $3\,615$~s to $40.5$~s), $121\times$ for \textsc{UCoDe}, $96\times$ for \textsc{CommDGI}, $38\times$ for \textsc{DGCluster}, $33\times$ for \textsc{GNNS} (solving all 10 \textsc{Ground-Truth} graphs including \texttt{ogbn-products}), $12\times$ for \textsc{DMoN}, and $2.0\times$ for \textsc{MAGI} (whose random-walk sampling and $k$-means post-processing remain CPU-bound). Because several 1T~CPU runs hit the 1-hour wall-clock cap before completing their epoch budgets, normalizing by completed epochs/iterations reveals even stronger per-epoch GPU speedups: $177\times$ for \textsc{LIM}, $146\times$ for \textsc{UCoDe}, $117\times$ for \textsc{CommDGI}, $50\times$ for \textsc{GNNS}, $39\times$ for \textsc{DGCluster}, $13\times$ for \textsc{DMoN}, and $6.1\times$ for \textsc{MAGI} ($2.6\times$ on 32T~CPU).

Figure~\ref{fig:efficiency} (right) shows the modularity gain $\Delta Q = Q_{\text{accel}} - Q_{1\text{T}}$ on compute-bound instances across both datasets. For \textsc{VieClus}, running its evolutionary search across 32 MPI processes improves modularity slightly ($\Delta Q \in [0, +0.002]$) on medium graphs, but duplicating graph data across 32 MPI ranks exceeds the 120~GiB RAM limit on the largest instances (\emph{MLE} band). For neural methods, comparing completed epochs on 1T~CPU (Table~\ref{tab:iterations}), 32T~CPU (Table~\ref{tab:iterations_cpu32}), and GPU (Table~\ref{tab:iterations_gpu}) explains these gains. While small graphs finish all epochs within an hour on 1T~CPU, larger networks such as \texttt{coauthor-physics} and \texttt{ogbn-arxiv} stop early at the 1-hour limit (for example, \textsc{DGCluster} completes $270/300$ epochs on \texttt{ogbn-arxiv}, and \textsc{LIM} completes $111/300$ on \texttt{coauthor-physics}). Finishing all epochs on 32T~CPU or GPU rescues these runs and boosts modularity by $\Delta Q \in [+0.002, +0.22]$ (Figure~\ref{fig:efficiency}, right, epoch-rescue regime), whereas occasional small negative shifts ($\Delta Q \in [-0.02, 0)$) reflect stochastic initialization and floating-point variance across backends. However, the RTX~4090's 24~GiB VRAM ceiling is tighter than 120~GiB of host RAM, so full-graph GNNs hit \textsc{MLE} on smaller graphs on GPU than on CPU (orange diamonds in the \emph{MLE} band). For example, \textsc{CommDGI} needs $28.3$~GiB on \texttt{coauthor-physics}, so it finishes on 32T~CPU but hits \textsc{MLE} on the GPU.

\subsection{Hyperparameter Sensitivity (Protocol~B)}

\begin{table}[!ht]
    \centering
    \caption{Modularity ($Q$) achieved under out-of-the-box defaults versus 50-trial Optuna Bayesian hyperparameter tuning (\textbf{Protocol~B}) on Cora, CiteSeer, and PubMed. For fixed-$k$ neural models tuned under the cluster-free regime ($k = \lceil\sqrt{n}\rceil$), the default baseline under the same cluster budget is reported alongside the tuning gain ($\Delta Q$). For \textsc{COMBO} on PubMed (where the default timed out), $+0.740$ denotes the achieved tuned modularity; small negative $\Delta Q$ values reflect stochastic variance between the 5-trial defaults and single-seed Optuna runs.}
    \label{tab:protocol_b}
    \vspace{0.5em}
    \begin{tabular*}{\textwidth}{@{\extracolsep{\fill}}ll rr rr rr@{}}
        \toprule
        & & \multicolumn{2}{c}{\textbf{Cora}} & \multicolumn{2}{c}{\textbf{CiteSeer}} & \multicolumn{2}{c}{\textbf{PubMed}} \\
        \cmidrule(lr){3-4} \cmidrule(lr){5-6} \cmidrule(lr){7-8}
        Method & Tuned Parameters & Def. & $\Delta Q$ & Def. & $\Delta Q$ & Def. & $\Delta Q$ \\
        \midrule
        \textsc{Leiden}         & $\gamma$                           & 0.822 & $+0.001$ & 0.893 & $0.000$  & 0.784 & $0.000$  \\
        \textsc{Louvain}        & $\gamma$, tol.                     & 0.815 & $-0.005$ & 0.890 & $-0.001$ & 0.771 & $+0.001$ \\
        \textsc{COMBO}          & $\gamma$, max com.                 & 0.824 & $0.000$  & 0.893 & $0.000$  & TLE   & $+0.740$ \\
        \textsc{Walktrap}       & walk steps $t$                     & 0.765 & $+0.024$ & 0.826 & $+0.028$ & 0.711 & $+0.016$ \\
        \textsc{CluStRE}        & mode, passes, $\alpha,\beta,\tau$  & 0.550 & $+0.268$ & 0.612 & $+0.277$ & 0.386 & $+0.393$ \\
        \textsc{Hollocou}       & $\delta$, $\text{vol}_{\max}$      & 0.406 & $+0.082$ & 0.683 & $-0.010$ & 0.355 & $-0.011$ \\
        \midrule
        \textsc{GNNS}           & $\gamma$, rank $r$, steps          & 0.780 & $+0.019$ & 0.855 & $+0.015$ & 0.736 & $+0.028$ \\
        \textsc{DGCluster}      & $\lambda$, lr, base model          & 0.815 & $-0.001$ & 0.875 & $-0.001$ & 0.738 & $+0.006$ \\
        \textsc{MAGI} (SAGE)    & $\tau$, lr, wd, scale, arch.       & 0.786 & $+0.003$ & 0.878 & $+0.001$ & 0.641 & $+0.049$ \\
        \textsc{MAGI} (GCN)     & $\tau$, lr, wd, scale, arch.       & 0.710 & $+0.064$ & 0.817 & $+0.049$ & 0.399 & $+0.106$ \\
        \textsc{LIM}            & $\gamma, \alpha, \beta, \nu$, lr   & 0.768 & $+0.002$ & 0.800 & $+0.018$ & 0.654 & $+0.011$ \\
        \textsc{DMoN}           & arch., lr, collapse, drop.         & 0.744 & $+0.001$ & 0.843 & $-0.011$ & 0.323 & $-0.003$ \\
        \textsc{UCoDe}          & hid., lr, wd                       & 0.669 & $+0.001$ & 0.687 & $-0.004$ & 0.603 & $-0.006$ \\
        \textsc{CommDGI}        & $T, \alpha, \beta$, lr, wd, hid.   & 0.758 & $+0.013$ & 0.813 & $+0.009$ & 0.003 & $+0.687$ \\
        \bottomrule
    \end{tabular*}
\end{table}

To test how strongly algorithm rankings depend on hyperparameter tuning versus default settings, \textbf{Protocol~B} runs 50 trials of Bayesian optimization with Optuna~\cite{optuna2019} on Cora, CiteSeer, and PubMed. The search maximizes unsupervised modularity $Q$ under the cluster-free regime ($k = \lceil\sqrt{n}\rceil$). Table~\ref{tab:protocol_b} compares default modularity scores under the same cluster budget against the gains from tuning ($\Delta Q$).

The results show a clear difference in parameter sensitivity between classical and neural methods. Classical modularity heuristics (\textsc{Leiden}, \textsc{Louvain}, and \textsc{COMBO}) show almost no sensitivity ($\lvert\Delta Q\rvert \le 0.005$) because their default resolution parameter ($\gamma = 1.0$) already matches standard Newman--Girvan modularity. On PubMed, tuning \textsc{COMBO}'s resolution and community cap also allows it to finish within the one-hour limit ($Q = 0.740$). For \textsc{Walktrap}, tuning the random-walk length $t \in [2, 12]$ gives small, steady gains ($+0.016$ to $+0.028$). Allowing multi-pass refinement in \textsc{CluStRE} (\texttt{clustre-strong}) increases modularity by $+0.268$ to $+0.393$ over single-pass streaming (\texttt{clustre-fast}), bringing it within $0.005$ of \textsc{Leiden} on all three citation networks.

For learning-based methods, comparing the default scores in Table~\ref{tab:protocol_b} ($k = \lceil\sqrt{n}\rceil$) with those in Table~\ref{tab:mod_gt} ($k = |C|$) highlights an important cluster-count effect. When fixed-$k$ neural models are restricted to the small number of ground-truth classes in Protocol~A ($|C| = 6$ on CiteSeer and $|C| = 7$ on Cora), their maximum achievable modularity is capped (for example, $Q = 0.722$ for \textsc{MAGI}-SAGE and $0.698$ for \textsc{CommDGI} on CiteSeer). Raising the cluster budget to $k = \lceil\sqrt{n}\rceil = 58$ in Table~\ref{tab:protocol_b} immediately increases their untuned modularity to $0.878$ and $0.813$. At the same time, finer partitions that maximize topological modularity split broad semantic classes into smaller sub-communities, which explains why tuning for $Q$ improves structural modularity rather than semantic NMI. Beyond the cluster budget $k$, neural models that balance multiple loss terms or depend on temperature scaling also benefit strongly from hyperparameter tuning, whereas single-objective models such as \textsc{DGCluster}, \textsc{DMoN}, and \textsc{UCoDe} show minimal tuning gains ($\Delta Q \le +0.006$, with \textsc{DMoN} suffering from the large $k = 141$ budget on PubMed). \textsc{GNNS} gains $+0.015$ to $+0.028$ by tuning its subspace rank and step count, while full-graph \textsc{MAGI} (GCN) improves by $+0.049$ to $+0.106$ and mini-batch \textsc{MAGI} (GraphSAGE) improves by $+0.049$ on PubMed. Most notably, \textsc{CommDGI}, which combines deep graph infomax, $k$-means clustering temperature, and modularity losses, collapses under default settings on PubMed ($Q = 0.003$ at $k = \lceil\sqrt{n}\rceil = 141$, and $Q = 0.484$ at $k=3$), but reaches $Q = 0.690$ after tuning its loss weights and temperature. Even after 50 trials of per-instance Bayesian optimization, however, no learning-based algorithm beats the untuned modularity of \textsc{VieClus} or \textsc{Leiden} on any of the three networks.

\subsection{Controlled Synthetic Regimes (ADC-SBM)}

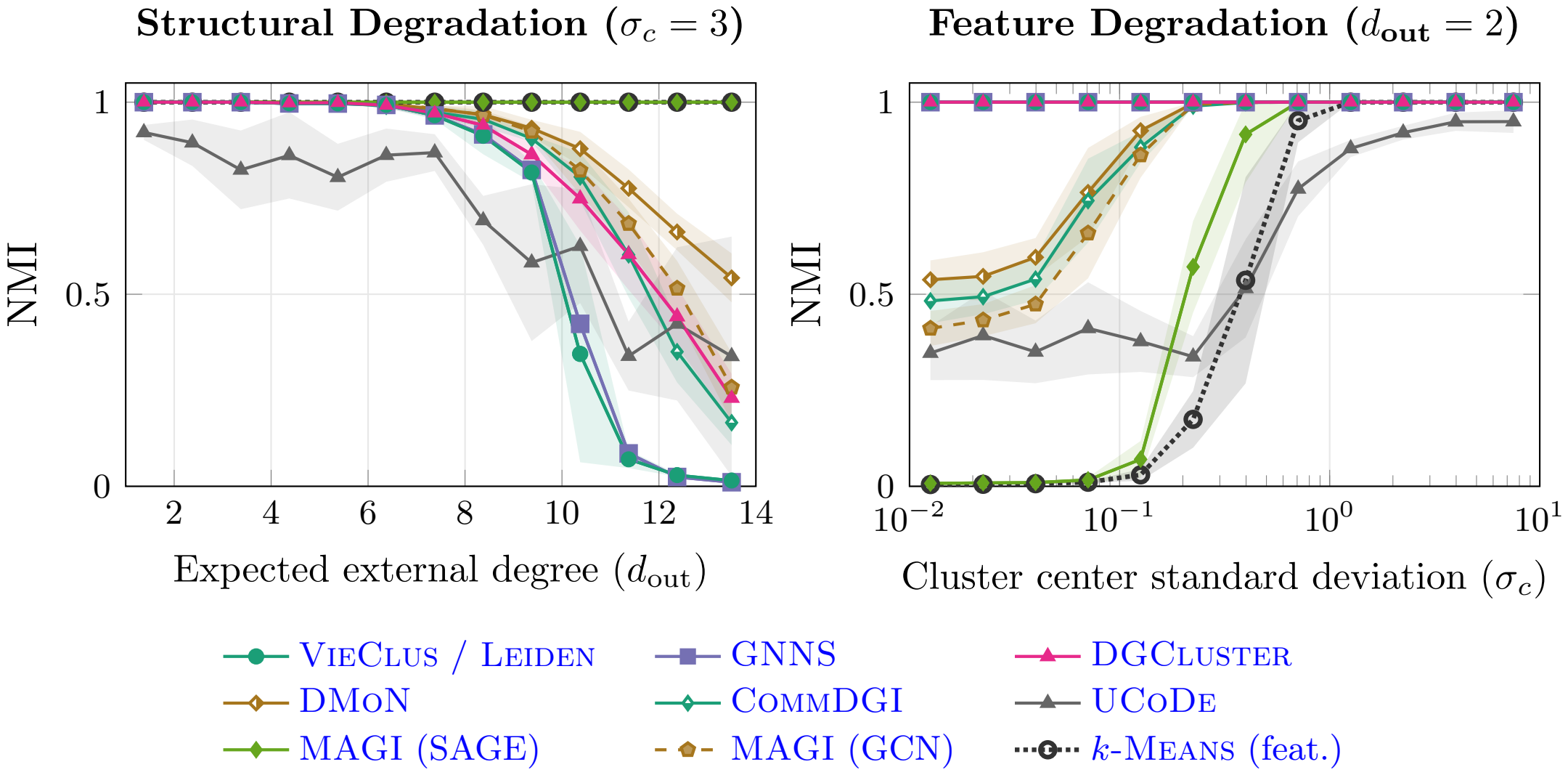
\begin{figure*}[!ht]
    \centering
    \begin{tikzpicture}
        \begin{groupplot}[
                group style={
                        group size=2 by 1,
                        horizontal sep=1.4cm
                    },
                height=0.33\textwidth,
                width=0.46\textwidth,
                ymin=0, ymax=1.05,
                axis lines=box,
                tick label style={font=\footnotesize},
                label style={font=\small},
                title style={font=\small\bfseries},
                grid=major,
                major grid style={gray!18, thin},
                legend style={
                        draw=none,
                        legend columns=3,
                        legend cell align=left,
                        font=\footnotesize,
                        /tikz/every even column/.append style={column sep=0.45cm}
                    }
            ]

            \nextgroupplot[
                xmin=1.0, xmax=14.0,
                xlabel={Expected external degree ($d_{\text{out}}$)},
                ylabel={NMI},
                ylabel near ticks,
                title={Structural Degradation ($\sigma_c = 3$)}
            ]
            \foreach \alg/\col in {vieclus/Dark2-A,dgcluster/Dark2-D,dmon/Dark2-G,commdgi/Dark2-A,ucode/Dark2-H,magi/Dark2-E,magi_gcn/Dark2-G,kmeans/black}{
                    \expanded{
                        \noexpand\addplot[draw=none, name path=dlo_\alg, forget plot] table[x=dout, y=\alg_lo, col sep=comma] {data/adc_sbm_dout_binned.csv};
                        \noexpand\addplot[draw=none, name path=dhi_\alg, forget plot] table[x=dout, y=\alg_hi, col sep=comma] {data/adc_sbm_dout_binned.csv};
                        \noexpand\addplot[fill=\col, fill opacity=0.12, draw=none, forget plot] fill between[of=dlo_\alg\space and dhi_\alg];
                    }
                }
            \foreach \alg in {vieclus,gnns,dgcluster,dmon,commdgi,ucode,magi}{
                    \expanded{
                        \noexpand\addplot[refstyle={\alg}, sharp plot, solid, thick, mark options={solid, scale=0.85}] table[x=dout, y={\alg}, col sep=comma] {data/adc_sbm_dout_binned.csv};
                    }
                }
            \addplot[color=Dark2-G, sharp plot, dashed, thick, mark=pentagon*, mark options={solid, fill=Dark2-G!75!white, scale=0.9}] table[x=dout, y=magi_gcn, col sep=comma] {data/adc_sbm_dout_binned.csv};
            \addplot[color=black!80, sharp plot, densely dotted, very thick, mark=o, mark options={solid, fill=white, scale=0.95}] table[x=dout, y=kmeans, col sep=comma] {data/adc_sbm_dout_binned.csv};
            \addplot[refstyle={magi}, sharp plot, solid, thick, mark options={solid, scale=0.80}, forget plot] table[x=dout, y=magi, col sep=comma] {data/adc_sbm_dout_binned.csv};
            \addplot[refstyle={gnns}, sharp plot, solid, thick, mark options={solid, scale=1.0}, forget plot] table[x=dout, y=gnns, col sep=comma] {data/adc_sbm_dout_binned.csv};
            \addplot[refstyle={vieclus}, sharp plot, solid, thick, mark options={solid, scale=0.82}, forget plot] table[x=dout, y=vieclus, col sep=comma] {data/adc_sbm_dout_binned.csv};
            \addplot[refstyle={dgcluster}, sharp plot, solid, thick, mark options={solid, scale=0.72}, forget plot] table[x=dout, y=dgcluster, col sep=comma] {data/adc_sbm_dout_binned.csv};

            \nextgroupplot[
                xmode=log,
                xmin=0.01, xmax=10.0,
                xlabel={Cluster center standard deviation ($\sigma_c$)},
                ylabel={NMI},
                ylabel near ticks,
                title={Feature Degradation ($d_{\text{out}} = 2$)},
                legend to name=sharedlegend2
            ]
            \foreach \alg/\col in {vieclus/Dark2-A,dgcluster/Dark2-D,dmon/Dark2-G,commdgi/Dark2-A,ucode/Dark2-H,magi/Dark2-E,magi_gcn/Dark2-G,kmeans/black}{
                    \expanded{
                        \noexpand\addplot[draw=none, name path=slo_\alg, forget plot] table[x=sigma, y=\alg_lo, col sep=comma] {data/adc_sbm_sigma_binned.csv};
                        \noexpand\addplot[draw=none, name path=shi_\alg, forget plot] table[x=sigma, y=\alg_hi, col sep=comma] {data/adc_sbm_sigma_binned.csv};
                        \noexpand\addplot[fill=\col, fill opacity=0.12, draw=none, forget plot] fill between[of=slo_\alg\space and shi_\alg];
                    }
                }
            \foreach \alg in {vieclus,gnns,dgcluster,dmon,commdgi,ucode,magi}{
                    \expanded{
                        \noexpand\addplot[refstyle={\alg}, sharp plot, solid, thick, mark options={solid, scale=0.85}] table[x=sigma, y={\alg}, col sep=comma] {data/adc_sbm_sigma_binned.csv};
                    }
                }
            \addplot[color=Dark2-G, sharp plot, dashed, thick, mark=pentagon*, mark options={solid, fill=Dark2-G!75!white, scale=0.9}] table[x=sigma, y=magi_gcn, col sep=comma] {data/adc_sbm_sigma_binned.csv};
            \addplot[color=black!80, sharp plot, densely dotted, very thick, mark=o, mark options={solid, fill=white, scale=0.95}] table[x=sigma, y=kmeans, col sep=comma] {data/adc_sbm_sigma_binned.csv};
            \addplot[refstyle={magi}, sharp plot, solid, thick, mark options={solid, scale=0.80}, forget plot] table[x=sigma, y=magi, col sep=comma] {data/adc_sbm_sigma_binned.csv};
            \addplot[refstyle={gnns}, sharp plot, solid, thick, mark options={solid, scale=1.0}, forget plot] table[x=sigma, y=gnns, col sep=comma] {data/adc_sbm_sigma_binned.csv};
            \addplot[refstyle={vieclus}, sharp plot, solid, thick, mark options={solid, scale=0.82}, forget plot] table[x=sigma, y=vieclus, col sep=comma] {data/adc_sbm_sigma_binned.csv};
            \addplot[refstyle={dgcluster}, sharp plot, solid, thick, mark options={solid, scale=0.72}, forget plot] table[x=sigma, y=dgcluster, col sep=comma] {data/adc_sbm_sigma_binned.csv};

            \addlegendentry{\textsc{VieClus} / \textsc{Leiden}}
            \addlegendentry{\textsc{GNNS}}
            \addlegendentry{\textsc{DGCluster}}
            \addlegendentry{\textsc{DMoN}}
            \addlegendentry{\textsc{CommDGI}}
            \addlegendentry{\textsc{UCoDe}}
            \addlegendentry{\textsc{MAGI} (SAGE)}
            \addlegendentry{\textsc{MAGI} (GCN)}
            \addlegendentry{\textsc{$k$-Means} (feat.)}

        \end{groupplot}
    \end{tikzpicture}

    \vspace{0.2em}
    \ref{sharedlegend2}

    \caption{Ground-truth community recovery (NMI) on synthetic attributed networks generated with the ADC-SBM benchmark ($n = 1\,000$ vertices, $k = 4$ clusters, average degree $d = 20$, intra-cluster feature standard deviation $\sigma = 1$), including a feature-only $k$-means reference baseline ($k = 4$, dotted black line). Left: structural degradation via increasing expected external degree $d_{\text{out}} \in [1, 14]$ at fixed informative features ($\sigma_c = 3$). Right: feature degradation via decreasing cluster center separation $\sigma_c \in [10^{-2}, 10^{1}]$ at fixed strong community topology ($d_{\text{out}} = 2$). Markers show means and shaded ribbons show $\pm 1\text{ SD}$ across independent graph realizations within non-overlapping bins of width $\Delta d_{\text{out}} = 1.0$ ($4$ graph instances per bin, left) and $0.25\text{ dex}$ ($5$ graph instances per bin, right). \textsc{Leiden} matches \textsc{VieClus} almost identically across both sweeps.}
    \Description{Two line plots showing binned NMI scores with shaded standard deviation bands of clustering algorithms and a feature-only k-means baseline on ADC-SBM synthetic graphs under structural degradation (varying d_out) and feature degradation (varying sigma_c).}
    \label{fig:adcsbm}
\end{figure*}

To study how clustering algorithms balance graph structure against node attributes, we test them on synthetic attributed networks generated with the ADC-SBM model (Section~\ref{sec:datasets}). These experiments show how different methods respond when either the structural signal or the attribute signal degrades, and include a feature-only $k$-means baseline ($k = 4$ on raw node features) to separate genuine graph--attribute fusion from pure feature clustering. We run two fine-grained parameter sweeps on graphs with $n = 1\,000$ vertices, $k = 4$ clusters, average degree $d = 20$, and within-cluster feature spread $\sigma = 1$. First, the \emph{structural degradation} sweep increases the expected external degree $d_{\text{out}}$ from $1$ to $14$ in steps of $0.25$ ($53$ instances) while keeping cluster features well separated ($\sigma_c = 3$). Second, the \emph{feature degradation} sweep varies the cluster center standard deviation $\sigma_c$ logarithmically from $10^{-2}$ (overlapping noisy features) to $10^{1}$ (well-separated features) at $20$ steps per decade ($61$ instances) while keeping the graph topology strongly modular ($d_{\text{out}} = 2$). Because each point is an independent random graph realization, Figure~\ref{fig:adcsbm} averages adjacent steps into non-overlapping bins of width $\Delta d_{\text{out}} = 1.0$ ($4$ instances per bin) and $0.25\text{ dex}$ in $\sigma_c$ ($5$ instances per bin), plotting the within-bin mean and $\pm 1\text{ SD}$ band.

Figure~\ref{fig:adcsbm} summarizes both sweeps (reporting bin-averaged NMI values matching the plotted markers). Under structural degradation (Figure~\ref{fig:adcsbm}, left), topology-only methods (\textsc{VieClus}, \textsc{Leiden}, and \textsc{GNNS}) recover the planted clusters almost perfectly up to $d_{\text{out}} \approx 8$. Beyond that point, they drop sharply as the stochastic block model nears its theoretical detectability limit, falling below $\text{NMI} = 0.09$ by the $d_{\text{out}} \approx 11.4$ bin. At the opposite extreme, feature-only $k$-means ignores the noisy edges completely and maintains $\text{NMI} = 1.000$ across the entire sweep because the Gaussian features ($\sigma_c = 3$) are cleanly separable. Attribute-aware GNNs fall between these two extremes: at the $d_{\text{out}} \approx 11.4$ bin, \textsc{DMoN} reaches $\text{NMI} = 0.776$, \textsc{MAGI} (GCN) reaches $0.684$, \textsc{DGCluster} reaches $0.604$, and \textsc{CommDGI} reaches $0.603$, showing that neighborhood aggregation over noisy edges still dilutes clean node features for most message-passing architectures.

Comparing the two variants of \textsc{MAGI}, namely the two-stage GraphSAGE encoder (\textsc{MAGI}-SAGE) and the single-stage full-graph GCN encoder (\textsc{MAGI}-GCN), against the feature-only $k$-means baseline reveals a clear trade-off in message passing. Under structural degradation (Figure~\ref{fig:adcsbm}, left), \textsc{MAGI}-SAGE matches feature-only $k$-means at $\text{NMI} = 1.000$ across the entire sweep up to $d_{\text{out}} = 14$. Because GraphSAGE concatenates each node's own features with its sampled neighborhood average, it preserves clean node-feature separation even when $70\%$ of edges cross cluster boundaries. Conversely, under feature degradation (Figure~\ref{fig:adcsbm}, right), when features become pure noise ($\sigma_c \le 0.1$) on a clean graph topology ($d_{\text{out}} = 2$), \textsc{MAGI}-SAGE tracks feature-only $k$-means closely and collapses to $\text{NMI} \approx 0.01$--$0.02$. Here, \textsc{MAGI}-GCN retains $\text{NMI} = 0.411$ at the lowest bin ($\sigma_c \approx 0.013$, rising to $0.659$ at $\sigma_c \approx 0.071$) because full-graph degree-normalized neighborhood averaging smooths out zero-mean feature noise across well-connected communities. A similar pattern appears across the other GNNs: \textsc{DGCluster} relies mainly on its pairwise modularity-similarity matrix and keeps $\text{NMI} = 1.000$ across all $\sigma_c \in [10^{-2}, 10^{1}]$ alongside \textsc{VieClus} and \textsc{GNNS}, while \textsc{DMoN} ($\text{NMI} = 0.538$ at $\sigma_c \approx 0.013$ and $0.543$ at the $d_{\text{out}} \approx 13.5$ bin) and \textsc{CommDGI} ($0.483$ at $\sigma_c \approx 0.013$) genuinely fuse both signals to stay well above feature-only $k$-means in the noisy-feature regime. (We omit \textsc{LIM} from Figure~\ref{fig:adcsbm} because its coarse initialization often collapses to a single cluster on these synthetic graphs.)

\section{Discussion}\label{sec:discussion}\label{sec:conclusion}
Our experimental benchmark of 17 modularity-based clustering algorithms connects two research communities that have largely developed in isolation: classical combinatorial optimization and deep graph representation learning. Evaluating both paradigms under identical time, memory, and hardware budgets reveals clear trade-offs between topological optimization quality, semantic community recovery, scalability, and ease of use.

When the goal is pure modularity maximization or fast partitioning of unattributed graphs, classical combinatorial methods remain the clear best choice. The memetic solver \textsc{VieClus} reaches the highest modularity on every instance it completes across both attributed and featureless datasets, and matches exact branch-and-cut (\textsc{Bayan}) and MaxSAT solutions on all small verification instances. For most practical applications, \textsc{Leiden} provides the best out-of-the-box trade-off between quality and speed: using its default 2-iteration budget, it terminates automatically in milliseconds to seconds without requiring a user-specified time limit or parameter tuning, while coming within $1\%$ of \textsc{VieClus}'s 1-hour modularity on the \textsc{Ground-Truth} suite (and running additional refinement iterations or multi-start restarts could narrow this small residual gap further). At web scale, where even multilevel heuristics exceed memory limits, single-pass streaming algorithms (\textsc{CluStRE} and \textsc{Hollocou}) partition graphs with $3.3$~billion edges (\texttt{uk-2007-05}) using only a few gibibytes of RAM. Moreover, enabling multi-pass quotient-graph refinement in \textsc{CluStRE} closes nearly the entire modularity gap to \textsc{Leiden} on medium-scale networks.

At the same time, our results show why learning-based methods have gained popularity on attributed networks. In real-world citation and co-purchasing graphs, semantic class labels often disagree with purely structural modularity. By combining node attributes with graph topology, GNNs such as \textsc{MAGI}, \textsc{DGCluster}, \textsc{CommDGI}, and \textsc{UCoDe} match or beat classical heuristics in NMI and ARI. Our experiments clarify two key mechanisms governing neural clustering:
\begin{itemize}
    \item \textbf{Cluster count constraints versus attribute utility:} Under Protocol~A, fixed-$k$ neural models appear much weaker in modularity than classical methods partly because they are restricted to the small number of semantic classes $|C|$, whereas classical methods naturally split graphs into dozens of finer communities. When given the same larger cluster budget ($k = \lceil\sqrt{n}\rceil$ in Protocol~B), untuned GNN modularity rises substantially. Conversely, cluster-free GNNs (\textsc{DGCluster} and \textsc{LIM}) still outperform classical heuristics in NMI without knowing $|C|$, confirming that node attributes genuinely improve semantic recovery.
    \item \textbf{Message-passing resilience to structural versus attribute noise:} Our synthetic ADC-SBM sweeps show that GNN architecture determines failure modes under noise. Concatenating ego-features with neighborhood representations (as in \textsc{MAGI}-SAGE) protects against noisy edges when attributes are clean, but fails when attributes are noisy. Full-graph Laplacian smoothing (\textsc{MAGI}-GCN) or hybrid structural similarity (\textsc{DGCluster}) better handles noisy attributes on clean graph structures.
\end{itemize}

Despite these strengths, current GNN clustering methods face severe practical bottlenecks in scalability and hyperparameter sensitivity. While GPU acceleration under Protocol~S speeds up neural training by $2\times$ to $153\times$ in wall-clock time (up to $177\times$ per epoch) and prevents early epoch truncation on medium graphs, most neural implementations construct dense $\mathcal{O}(n^2)$ matrices in host RAM or exceed the 24~GiB GPU VRAM limit on graphs with more than $10^5$ vertices. In addition, Protocol~B shows that multi-loss neural architectures can suffer from mode collapse under default parameters and require costly hyperparameter tuning on each dataset.

For practitioners choosing a clustering algorithm, these findings suggest three simple guidelines. First, on unattributed networks or large graphs with more than $10^5$ nodes, use \textsc{Leiden} for fast, high-modularity partitions, \textsc{VieClus} when maximum modularity is worth a longer runtime budget, or \textsc{CluStRE} when memory is tightly limited. Second, on small-to-medium attributed networks where semantic communities depend on node features, use \textsc{DGCluster} (when the number of clusters $k$ is unknown) or \textsc{MAGI} (when $k$ is known and a GPU is available). Third, when applying GNN clustering to a new domain without ground-truth labels for validation, avoid multi-term loss functions that require sensitive weight tuning, and prefer single-loss or modularity-guided models such as \textsc{DGCluster} or \textsc{UCoDe}.

Looking ahead, our results point to a clear opportunity for hybrid algorithm design. Current learning-based methods rely on slow gradient descent over soft assignments and dense matrix operations, whereas classical multilevel heuristics use fast, sparse discrete vertex moves but ignore node attributes. Early attributed extensions of \textsc{Louvain}, such as \textsc{I-Louvain}~\cite{combe2015ilouvain} (which adds an attribute-inertia term) and \textsc{EVA}~\cite{citraro2020eva} (which adds categorical attribute purity), explored this direction, but they rely on dense $\mathcal{O}(n^2)$ pairwise distances or discrete categorical labels and do not scale to modern high-dimensional continuous feature matrices. Combining sparse multilevel refinement and streaming quotient graphs with lightweight learned attribute similarities or sparse feature-$k$NN edges could bring the semantic accuracy of GNNs to billion-edge networks without the memory and tuning costs of current deep architectures. By releasing our open-source benchmarking harness, standardized datasets, and containerized solver wrappers, we aim to provide a reproducible foundation for developing and testing this next generation of community detection methods.

\section{Methods}\label{sec:methods}
This section details the mathematical definitions, algorithms, and experimental setup behind our benchmark. We first formalize the graph clustering problem and evaluation metrics, then review the 17 surveyed solvers across seven optimization paradigms, and finally describe our unified benchmarking interface, evaluation protocols, datasets, and computational environment.

\subsection{Problem Formulation and Quality Metrics}\label{sec:preliminary}

\paragraph*{\textbf{Graphs and clusterings.}}
An \emph{attributed graph} is defined as $G = (V, E, \mathcal{F})$, where $V = \{v_1, v_2, \dots, v_n\}$ is a set of $n$ vertices, $E \subseteq \binom{V}{2}$ is a set of $m$ undirected edges, and $\mathcal{F} = \{f_1, f_2, \dots, f_n\}$ is the set of node attribute vectors, with $f_i \in \mathbb{R}^x$ for each vertex $v_i$ and attribute dimension $x$. We write $n := |V|$ and $m := |E|$. For a vertex $u \in V$, its neighborhood is $N(u) := \{v \in V : \{u,v\} \in E\}$ and its degree is $\deg(u) := |N(u)|$. Let $A \in \{0,1\}^{n \times n}$ be the adjacency matrix of $G$, where $A_{ij} = 1$ if $\{v_i,v_j\} \in E$ and $A_{ij} = 0$ otherwise, and let $\mathbf{d} \in \mathbb{R}^n$ be the degree vector with $\mathbf{d}_i = \deg(v_i)$.

A \emph{clustering} $C$ of $G$ is a partition of the vertex set $V$ into $k$ disjoint subsets (clusters) $V_1, \dots, V_k$ such that $V_1 \cup \cdots \cup V_k = V$. Classical algorithms use only the graph structure $(V,E)$, whereas learning-based methods also use the node attributes $\mathcal{F}$ to find communities that are coherent in both link structure and feature similarity.

\paragraph*{\textbf{Modularity.}}
The \emph{modularity} score~\cite{girvan2002,Newman2006} of a clustering is the fraction of edges that fall within clusters minus the expected fraction if edges were added at random while preserving vertex degrees. Let $L_i := |\{\{u,v\} \in E : u,v \in V_i\}|$ denote the number of edges internal to cluster $V_i$. The modularity of $C$ is defined as
\[Q(C) := \sum_{i = 1}^{k}{\left(\frac{L_i}{m} - \left(\sum_{u \in V_i}{\frac{\deg(u)}{2m}}\right)^2 \right)}. \]
Modularity can also be written in matrix (spectral) form. Let $C \in \{0,1\}^{n \times k}$ be the cluster assignment matrix, where $C_{ip} = 1$ if vertex $v_i$ belongs to cluster $p$ and $C_{ip} = 0$ otherwise. Defining the \emph{modularity matrix} as $B := A - \frac{\mathbf{d}\mathbf{d}^\top}{2m}$, modularity is given by
\[ Q(C) = \frac{1}{2m} \operatorname{Tr}(C^\top B C). \]
This matrix formulation is the starting point for continuous and learning-based methods, which relax the binary matrix $C \in \{0,1\}^{n \times k}$ into a continuous soft-assignment matrix $S \in [0,1]^{n \times k}$ with rows summing to one.

\paragraph*{\textbf{Ground-truth recovery metrics.}}
On networks with known reference communities $T$, we measure agreement between a computed partition $C$ and $T$ using Normalized Mutual Information (NMI)~\cite{danon2005comparing} and the Adjusted Rand Index (ARI)~\cite{hubert1985}. NMI is an information-theoretic measure defined as $\text{NMI}(C, T) := I(C; T) / \sqrt{H(C)\,H(T)}$, where $H(C)$ and $H(T)$ are the Shannon entropies of the two clusterings and $I(C; T)$ is their mutual information, which quantifies how much knowing a node's computed cluster reduces uncertainty about its ground-truth label. NMI ranges from $0$ (independent partitions) to $1$ (identical partitions). ARI measures agreement over all $\binom{n}{2}$ vertex pairs by counting how often two vertices are placed together or separated in both $C$ and $T$, corrected for the agreement expected by chance. It equals $1$ for identical partitions, has an expected value of $0$ for random or single-cluster ($k=1$) partitions, and can be computed exactly from the contingency table in $\mathcal{O}(n \log n)$ time.

\paragraph*{\textbf{Graph neural networks.}}
Graph neural networks (GNNs) compute vector representations (embeddings) for vertices in an attributed graph by repeatedly aggregating feature information from local graph neighborhoods. In community detection, GNNs map vertices into an embedding space where structurally or semantically similar vertices lie close together. Learning-based clustering algorithms then infer communities by optimizing differentiable relaxations of modularity, mutual information, or contrastive loss functions defined over these embeddings or over soft cluster assignments.

\subsection{Algorithmic Taxonomy and Surveyed Methods}
We organize the surveyed community detection algorithms in Table~\ref{tab:comp} by their optimization paradigm, separating classical combinatorial algorithms from continuous and learning-based methods. Classical methods are grouped by their search mechanism (greedy/multilevel, random-walk, metaheuristic) and execution model (streaming, exact). Learning-based methods are grouped by whether they directly optimize a continuous modularity relaxation or use modularity to guide a contrastive or mutual-information objective. Within each group, methods are presented in chronological order.

\subsubsection{Classical Modularity Optimization Methods}

\paragraph*{\textbf{Greedy agglomeration and multilevel local search.}}
Early modularity maximizers used greedy agglomeration, repeatedly merging pairs of communities to increase modularity. Because purely agglomerative merging often creates unbalanced clusters and scales poorly, later algorithms shifted to multilevel local vertex moves.

\textbf{Clauset--Newman--Moore (\textsc{CNM})}~\cite{cnm2004} is a hierarchical agglomerative algorithm that starts with each vertex in its own singleton cluster and repeatedly merges the pair of communities giving the largest modularity gain. It builds a dendrogram of merges and returns the cut with maximum modularity in $\mathcal{O}(md \log n)$ time, where $d$ is the dendrogram depth.

\textbf{Wakita--Tsurumi (\textsc{WT})}~\cite{wt2007} improves on \textsc{CNM} by weighting modularity gains with a community-size consolidation ratio. This encourages more balanced merges and improves runtime scalability on large networks.

\textbf{\textsc{Louvain}}~\cite{louvain2008} replaces community-pair merging with greedy local vertex moves. Each vertex is moved to the neighboring community that gives the largest positive modularity gain. Once no single-vertex move can improve modularity, communities are contracted into supernodes and the process repeats on the coarsened graph. Each pass takes linear time in the number of edges, and only a few passes are needed in practice.

\textbf{\textsc{Leiden}}~\cite{leiden2019} fixes a known flaw of \textsc{Louvain}, which can produce internally disconnected communities. \textsc{Leiden} adds a refinement phase before coarsening that splits and regroups sub-communities through randomized, non-greedy merges, guaranteeing that all communities remain connected and locally optimal.

\paragraph*{\textbf{Random-walk and flow baselines.}}
We include two widely used baselines that define communities through random walks rather than modularity, providing a comparison against flow-based community definitions.

\textbf{\textsc{Walktrap}}~\cite{walktrap2005} uses the idea that short random walks tend to stay inside densely connected communities. It defines a distance between vertices based on their $t$-step random-walk transition probabilities and merges communities bottom-up like \textsc{CNM}, cutting the resulting dendrogram at the partition with highest modularity. Its runtime is $\mathcal{O}(m n d)$ for dendrogram depth $d$.

\textbf{\textsc{Infomap}}~\cite{infomap2008} frames community detection as a coding problem, finding a partition that minimizes the expected description length of a random walk under the Map Equation. It combines a \textsc{Louvain}-like multilevel search with submodule and supermodule moves to escape local minima.

\paragraph*{\textbf{Metaheuristics and memetic search.}}
Metaheuristic and ensemble methods invest additional compute time to escape local optima that trap simple greedy search. Examples include Variable Neighborhood Search (\textsc{VNS})~\cite{vns2012}, its decomposition extension \textsc{ADVNDS}~\cite{advnds2019}, and the ensemble method \textsc{CGGCi-RG}~\cite{cggci_rg2012}, which combines recurring community structures across multiple runs.

\textbf{\textsc{COMBO}}~\cite{combo2014} considers pairs of communities and optimizes full vertex redistributions between them using Kernighan--Lin-style moves, rather than moving one vertex at a time. By combining merges, splits, and recombinations in a single move type, \textsc{COMBO} reaches higher modularity than greedy search, running in $\mathcal{O}(n^2 \log C)$ time for $C$ clusters.

\textbf{\textsc{VieClus}}~\cite{vieclus2018} is a parallel memetic (evolutionary) algorithm that maintains a population of partitions and creates new candidate solutions through recombination and mutation. Its recombination operator uses overlay clustering, keeping two vertices in the same cluster only if they share a cluster in both parent partitions, and then refines the offspring with multilevel local search. \textsc{VieClus} runs until a fixed time limit and returns the best partition found.

\paragraph*{\textbf{Streaming algorithms.}}
Most classical algorithms require random access to the entire graph in memory, which is difficult on billion-edge networks. Streaming algorithms process vertices or edges sequentially in one or a few passes under a small memory footprint.

\textbf{\textsc{Hollocou}}~\cite{hollocou2017} is a one-pass edge-streaming algorithm. Starting from singleton clusters, it processes edges $(u,v)$ one by one and merges the smaller-volume endpoint community into the larger one whenever both community volumes are below a threshold $v_{\max}$. Under random edge arrival, this rule approximates greedy modularity maximization.

\textbf{\textsc{CluStRE}}~\cite{clustre2025} uses a node-streaming model where each vertex arrives together with its adjacency list. In its one-pass light streaming mode (evaluated in Protocol~A), each arriving node joins the neighbor community that maximizes modularity gain, similar to a single \textsc{Louvain} step. In its multi-pass configurations (evaluated in Protocol~B), \textsc{CluStRE} maintains a compressed quotient graph during streaming and refines it across passes.

\paragraph*{\textbf{Exact solvers.}}
Because modularity maximization is NP-hard~\cite{Brandes2008}, exact solvers use exponential-time search such as integer linear programming (ILP) or weighted partial MaxSAT~\cite{maxsat2025} to certify globally optimal partitions on small networks.

\textbf{\textsc{Bayan}}~\cite{bayan2024} is an exact branch-and-cut algorithm that formulates modularity maximization as an integer program over binary pairwise co-membership variables, subject to triangular transitivity constraints on all node triples. It computes upper bounds from linear programming relaxations and lower bounds using \textsc{COMBO}, branching until the optimality gap is closed.

\subsubsection{Learning-Based Methods}

\paragraph*{\textbf{Continuous and differentiable modularity maximization.}}
These methods replace discrete cluster IDs with continuous soft assignments, optimizing a differentiable modularity loss via gradient descent.

\textbf{\textsc{DMoN}}~\cite{dmon2023} passes node features through a GNN and a softmax layer to produce a soft assignment matrix, which is trained to maximize spectral modularity plus a collapse regularization term that prevents placing all vertices into one cluster.

\textbf{\textsc{GNNS}}~\cite{gnns2022} is a GNN-inspired continuous optimizer that updates soft cluster assignments directly through recurrent matrix multiplications with the modularity matrix, without trainable neural network weights or node attributes. It runs multiple random initializations in parallel batches and discretizes the highest-modularity solution.

\textbf{\textsc{DGCluster}}~\cite{dgcluster2024} removes the need to specify the number of clusters $k$ in advance. A GNN maps vertices onto the positive unit hypersphere so that inner products give pairwise co-membership probabilities for a differentiable modularity loss, optionally combined with an auxiliary similarity loss. Final clusters are then extracted from the embeddings using \textsc{BIRCH}~\cite{birch1996}.

\textbf{\textsc{LIM}}~\cite{lim2025} also avoids fixing $k$ in advance while using a single modularity loss. It first runs \textsc{Louvain} to find coarse community centers, trains a GCN to embed nodes, computes soft assignments from similarity to those centers, and optimizes spectral modularity end-to-end.

\paragraph*{\textbf{Contrastive and mutual-information objectives.}}
Instead of maximizing modularity alone, these methods use modularity to define positive and negative pairs or auxiliary losses in representation learning.

\textbf{\textsc{CommDGI}}~\cite{commdgi2020} extends Deep Graph Infomax by jointly maximizing mutual information between local node embeddings, a global graph summary, and learnable community centers in a soft $k$-means layer, guided by an auxiliary modularity loss.

\textbf{\textsc{UCoDe}}~\cite{ucode2023} applies a contrastive loss directly to the cluster-level modularity matrix $C^\top B C$, pushing diagonal (intra-community) modularity terms up and off-diagonal (inter-community) terms down within a single objective.

\textbf{\textsc{MAGI}}~\cite{magi2024} uses the sign of entries in the modularity matrix $B$ to define positive and negative node pairs for graph contrastive learning. A GNN encoder is trained with a contrastive loss over random-walk mini-batches (GraphSAGE backbone in our default setup, or full-graph GCN as an alternative) before applying $k$-means to the learned embeddings.

\subsection{Benchmarking Interface}\label{sec:evaluation}

As shown in Table~\ref{tab:comp}, more than half of the surveyed algorithms are research prototypes without a standard command-line interface. Even among packaged tools, input graph formats, output formats, and runtime/memory reporting vary widely. To ensure a fair comparison, we wrap all 17 algorithms behind a unified interface:
\[\textsc{Cluster}(G, T_{\max}, p, k, M_{\max}, \mathcal{F}, d)\]
where $G$ is the input graph, $T_{\max}$ is the wall-clock time limit, $p$ is the number of threads, $k$ is the target number of clusters, $M_{\max}$ is the memory limit in gibibytes (GiB), $\mathcal{F}$ are the node features, and $d \in \{\texttt{cpu}, \texttt{cuda}\}$ selects the execution device. Parallel solvers use $p$, fixed-$k$ solvers use $k$, attribute-aware solvers accept $\mathcal{F}$, and GPU-capable solvers use $d$.

In our open-source framework, a single execution harness drives all 17 solvers. Each algorithm is installed in its own isolated environment (a dedicated Python virtual environment or compiled C/C++ binary) and described by a declarative configuration manifest specifying its command-line options, supported capabilities, default settings, and tunable parameter ranges. Input graphs and node features are pre-converted once into compact binary compressed-sparse-row (CSR) and binary feature formats so that all solvers read identical inputs with minimal I/O overhead. During execution, each solver runs inside an isolated Linux \texttt{cgroup v2} scope that enforces $M_{\max}$ and records process-tree peak memory, paired with a per-run watchdog that terminates runs exceeding $T_{\max}$ plus its grace margin. Every output partition is then scored identically by a standalone C++ evaluator and logged in a structured JSON format.

When a dataset does not include node attributes (as on the \textsc{DIMACS} suite) but a solver requires features $\mathcal{F}$, we generate a deterministic 69-dimensional feature vector (\texttt{ldp+rni}) for each vertex. This vector concatenates a 5-dimensional standardized Local Degree Profile (vertex degree plus the minimum, maximum, mean, and standard deviation of neighbor degrees) with a 64-dimensional seeded Gaussian Random Node Initialization, providing structural and node-identifying signals without $\mathcal{O}(n^2)$ memory cost. When a solver requires a cluster count $k$, labeled \textsc{Ground-Truth} graphs provide the true class count $|C|$ (or $\max(16, |C|)$ for over-provisioning methods \textsc{DMoN}, \textsc{UCoDe}, and \textsc{GNNS}, following their original evaluation setups), while unlabeled \textsc{DIMACS} graphs use $k = \lceil\sqrt{n}\rceil$.

We use the authors' original source code or standard library implementations (\texttt{igraph}~\cite{igraph2006}, \texttt{cdlib}~\cite{cdlib2019}) with minimal changes, following three timing and reporting rules:
\begin{itemize}
    \item File parsing and writing cluster assignments to disk are excluded from algorithm runtime, and reported runtimes are mean per-trial solve times.
    \item For the anytime evolutionary solver \textsc{VieClus}, each trial runs for its configured time budget ($0.96\,T_{\max} = 3\,456$~s under a 1-hour wall-clock cap, leaving margin for I/O and shutdown) and returns the highest-modularity partition found.
    \item For neural methods, if training reaches $T_{\max}$ before finishing all epochs, the training loop stops cleanly and outputs the clustering from the current model (which may extend slightly past $T_{\max}$ during cluster extraction and evaluation within the $900$~s grace period).
\end{itemize}

\subsection{Protocols and Parameter Settings}

Our primary evaluation (\textbf{Protocol~A}) tests all algorithms out of the box on a single CPU thread ($p=1$) using author-recommended default parameters, avoiding any dataset-specific tuning. We complement Protocol~A with \textbf{Protocol~S} (hardware scaling), which runs parallel and neural solvers on 32 CPU threads and on an NVIDIA RTX~4090 GPU with default hyperparameters, and \textbf{Protocol~B} (hyperparameter tuning), which runs a 50-trial Optuna~\cite{optuna2019} Bayesian search maximizing modularity $Q$ on Cora, CiteSeer, and PubMed.

\paragraph*{\textbf{Default configurations (Protocol~A).}}
Among classical and topology-only methods (\textsc{CNM} has no tunable parameters), \textsc{Louvain}, \textsc{COMBO}, \textsc{Leiden} ($\beta = 0.01$, $2$ iterations), and \textsc{Bayan} (using the Gurobi solver~\cite{gurobi}) all use the standard resolution $\gamma = 1.0$. \textsc{Walktrap} uses walk length $t = 4$, \textsc{Infomap} uses $1$ outer trial, \textsc{Hollocou} uses maximum volume $v_{\max} = 10\,000$, \textsc{CluStRE} runs in one-pass light mode, \textsc{VieClus} runs with a $1$-hour time budget, and \textsc{GNNS} uses the \textsc{GNNS100} setup ($100$ random initializations, keep fraction $1/3$). Table~\ref{tab:gnn_defaults} lists the default architectures and training parameters for the six neural methods. For stochastic algorithms, we run five independent trials seeded by the run index ($0,\dots,4$), select the single partition achieving the highest unsupervised modularity $Q$, and evaluate all quality metrics ($Q$, NMI, and ARI) on that selected partition (per-instance five-seed means and standard deviations are provided in our repository).

\begin{table}[tbp]
    \centering
    \caption{Default architectures and training hyperparameters for the benchmarked neural clustering methods under Protocol~A.}
    \label{tab:gnn_defaults}
    \vspace{0.5em}
    \begin{tabular*}{\textwidth}{@{\extracolsep{\fill}}llrrl}
        \toprule
        Method & Hidden Layers & Epochs & LR & Method-Specific Hyperparameters \\
        \midrule
        \textsc{DMoN}      & $1 \times (512)$      & \numprint{1000} & $0.001$ & collapse reg.\ $= 1.0$, dropout $= 0.5$ \\
        \textsc{CommDGI}   & $1 \times (64)$       & \numprint{1001} & $0.001$ & $\alpha = 2.0$, $\beta = 5.0$, temperature $= 30$ \\
        \textsc{UCoDe}     & $1 \times (256)$      & \numprint{1000} & $0.001$ & weight decay $= 0.1$ \\
        \textsc{DGCluster} & $2 \times (256, 128)$ & \numprint{300}  & $0.001$ & GCN backbone, BIRCH threshold $= 0.5$ \\
        \textsc{MAGI}      & $2 \times (256, 256)$ & \numprint{400}  & $0.010$ & samples $(10, 10)$, walks $= 20 \times 4$, $\tau = 0.5$ \\
        \textsc{LIM}       & $1 \times (512)$      & \numprint{300}  & $0.001$ & Louvain res.\ $= 0.3$, temp.\ $= 30$, $\alpha = 0.001$ \\
        \bottomrule
    \end{tabular*}
\end{table}

\subsection{Datasets}\label{sec:datasets}

We evaluate all methods across three benchmark suites. First, the \textsc{Ground-Truth} suite (Table~\ref{tab:ground_truth_graphs}) contains 10 real-world attributed networks with known community labels standard in the GNN literature: the Planetoid citation graphs (Cora, CiteSeer, PubMed)~\cite{sen2008collective,yang2016revisiting}, the Amazon co-purchasing and Microsoft Academic co-authorship graphs (Amazon-Photo, Amazon-Computers, Coauthor-CS, Coauthor-Physics)~\cite{shchur2018pitfalls}, the Reddit social interaction graph~\cite{hamilton2017inductive}, and two Open Graph Benchmark networks (\texttt{ogbn-arxiv}, \texttt{ogbn-products})~\cite{hu2020open}. All graphs are converted to simple undirected graphs by symmetrizing directed edges and removing self-loops and parallel edges, while preserving all vertices (including isolated nodes, e.g., in CiteSeer) and using the standard benchmark node features without additional dataset-specific preprocessing. Second, the \textsc{DIMACS} suite (Appendix~\ref{sec:instances}, Table~\ref{tab:dimacs_instances}) contains 32 unattributed undirected graphs from the 10th DIMACS Implementation Challenge~\cite{dimacschallengegraphpartandcluster}, ranging from 34 vertices (\texttt{karate}) to $105.9$~million vertices and $3.3$~billion edges (\texttt{uk-2007-05}). Third, our synthetic suite uses the Attributed Degree-Corrected Stochastic Block Model (ADC-SBM)~\cite{adcsbm2022}, which plants $k$ clusters and controls edge noise via the expected total degree $d$ and expected external degree $d_{\text{out}} \le d$, while controlling Gaussian node-feature separation via the within-cluster standard deviation $\sigma$ and the cluster-center standard deviation $\sigma_c$.

\begin{table}[tbp]
    \centering
    \caption{\textsc{Ground-Truth} benchmark graphs. The $|C|$ column lists the number of ground-truth classes and $x$ lists the node feature dimension.}
    \label{tab:ground_truth_graphs}
    \vspace{0.5em}
    \begin{tabular*}{\textwidth}{@{\extracolsep{\fill}}lrrrr}
        \toprule
        Instance         & $n$                & $m$                 & $x$ & $|C|$         \\
        \midrule
        Cora             & \numprint{2708}    & \numprint{5278}     & \numprint{1433} & \numprint{7}  \\
        CiteSeer         & \numprint{3327}    & \numprint{4552}     & \numprint{3703} & \numprint{6}  \\
        Amazon-Photo     & \numprint{7650}    & \numprint{119081}   & \numprint{745}  & \numprint{8}  \\
        Amazon-Computers & \numprint{13752}   & \numprint{245861}   & \numprint{767}  & \numprint{10} \\
        Coauthor-CS      & \numprint{18333}   & \numprint{81894}    & \numprint{6805} & \numprint{15} \\
        PubMed           & \numprint{19717}   & \numprint{44324}    & \numprint{500}  & \numprint{3}  \\
        Coauthor-Physics & \numprint{34493}   & \numprint{247962}   & \numprint{8415} & \numprint{5}  \\
        ogbn-Arxiv       & \numprint{169343}  & \numprint{1157799}  & \numprint{128}  & \numprint{40} \\
        Reddit           & \numprint{232965}  & \numprint{57307946} & \numprint{602}  & \numprint{41} \\
        ogbn-Products    & \numprint{2449029} & \numprint{61859012} & \numprint{100}  & \numprint{47} \\
        \bottomrule
    \end{tabular*}
\end{table}

\subsection{Computational Environment}

All experiments were run on identical server nodes equipped with a 16-core (32-thread) Intel Xeon w5-3435X CPU, 125~GiB of RAM, and an NVIDIA GeForce RTX~4090 GPU with 24~GiB of VRAM (driver 560.35.03, CUDA~12.6), running Ubuntu~24.04.3~LTS (Linux kernel 6.8.0-107, GCC~13.3.0, Python~3.12.13). Each benchmark job ran exclusively on a node under Linux \texttt{cgroup} memory enforcement with a 1-hour wall-clock limit ($3\,600$~s, plus a $900$~s grace period for neural epoch termination) and a 120~GiB RAM limit (or 24~GiB VRAM on GPU). Runs exceeding the memory limit are recorded as \textsc{MLE}, and runs exceeding the 1-hour limit are recorded as \textsc{TLE}.

\subsection{Use of Large Language Models}

The study design, initial algorithm collection, baseline experiments, and original manuscript draft were completed by the authors without generative AI. During subsequent revisions, large language models (Anthropic Claude and Google Gemini) were used to assist with refactoring the benchmarking harness, generating plotting and data-processing scripts, auditing solver configurations and result consistency, and editing the text for clarity. All code, experimental runs, analyses, and scientific claims were independently verified by the authors, who take full responsibility for the final manuscript.

\section*{Funding}
The authors acknowledge support for the research of this work from the German Research Foundation (DFG), grant number SCHU 2567/5-1.

\section*{Author Contributions}
A.C., K.L., and C.S. conceived the study. K.L. and A.C. developed the benchmark framework, performed the experiments, and analyzed the data. K.L., A.C., and C.S. wrote the manuscript.

\section*{Competing Interests}
The authors declare no competing interests.

\section*{Data Availability}
All benchmark datasets are publicly available from their original sources (the 10th DIMACS Implementation Challenge~\cite{dimacschallengegraphpartandcluster}, Planetoid~\cite{yang2016revisiting}, Pitfalls of GNN Evaluation~\cite{shchur2018pitfalls}, GraphSAGE~\cite{hamilton2017inductive}, and Open Graph Benchmark~\cite{hu2020open}), and our deterministic ADC-SBM generator and complete raw experimental result logs (JSONL and CSV) are publicly available at \url{https://github.com/ClusterBenchmark/ClusterBenchmark} (an archival DOI will be minted upon publication). Interactive benchmark tables and plots are hosted at \url{https://clusterbenchmark.github.io/}.

\section*{Code Availability}
The complete benchmarking harness, standardized solver wrappers, preprocessing scripts, and figure-generation code are open-source and publicly available at \url{https://github.com/ClusterBenchmark/ClusterBenchmark} (an archival DOI will be minted upon publication).

\bibliographystyle{naturemag}
\bibliography{\jobname}

\appendix

\section{Benchmark Instances}
\label{sec:instances}
\begin{table}[H]
    \centering
    \caption{Graphs from the 10th DIMACS Implementation Challenge~\cite{dimacschallengegraphpartandcluster} used in our topology-only evaluation suite ($N=32$). These instances do not include vertex features or ground-truth community labels.}
    \label{tab:dimacs_instances}
    \vspace{0.5em}
    \small
    \begin{tabular*}{\textwidth}{@{\extracolsep{\fill}}lrr c lrr@{}}
        \toprule
        Instance & $n$ & $m$ & & Instance & $n$ & $m$ \\
        \midrule
        karate                 & \numprint{34}        & \numprint{78}         & & astro-ph               & \numprint{16706}     & \numprint{121251}     \\
        chesapeake             & \numprint{39}        & \numprint{170}        & & cond-mat               & \numprint{16726}     & \numprint{47594}      \\
        dolphins               & \numprint{62}        & \numprint{159}        & & as-22july06            & \numprint{22963}     & \numprint{48436}      \\
        lesmis                 & \numprint{77}        & \numprint{254}        & & cond-mat-2003          & \numprint{31163}     & \numprint{120029}     \\
        polbooks               & \numprint{105}       & \numprint{441}        & & cond-mat-2005          & \numprint{40421}     & \numprint{175691}     \\
        adjnoun                & \numprint{112}       & \numprint{425}        & & preferentialAttachment & \numprint{100000}    & \numprint{499985}     \\
        football               & \numprint{115}       & \numprint{613}        & & smallworld             & \numprint{100000}    & \numprint{499998}     \\
        jazz                   & \numprint{198}       & \numprint{2742}       & & G-n-pin-pout           & \numprint{100000}    & \numprint{501198}     \\
        celegansneural         & \numprint{297}       & \numprint{2148}       & & caidaRouterLevel       & \numprint{192244}    & \numprint{609066}     \\
        celegans-metabolic     & \numprint{453}       & \numprint{2025}       & & cnr-2000               & \numprint{325557}    & \numprint{2738969}    \\
        email                  & \numprint{1133}      & \numprint{5451}       & & eu-2005                & \numprint{862664}    & \numprint{16138468}   \\
        polblogs               & \numprint{1490}      & \numprint{16715}      & & in-2004                & \numprint{1382908}   & \numprint{13591473}   \\
        netscience             & \numprint{1589}      & \numprint{2742}       & & road-central           & \numprint{14081816}  & \numprint{16933413}   \\
        power                  & \numprint{4941}      & \numprint{6594}       & & uk-2002                & \numprint{18520486}  & \numprint{261787258}  \\
        hep-th                 & \numprint{8361}      & \numprint{15751}      & & road-usa               & \numprint{23947347}  & \numprint{28854312}   \\
        PGPgiantcompo          & \numprint{10680}     & \numprint{24316}      & & uk-2007-05             & \numprint{105896555} & \numprint{3301876564} \\
        \bottomrule
    \end{tabular*}
\end{table}

\section{Memory Usage and Training Convergence}
\label{sec:memory}

\begin{table}[H]
    \centering
    \caption{Peak memory consumption in gibibytes (GiB) of the evaluated algorithms on the \textsc{Ground-Truth} dataset under Protocol~A (recorded via Linux \texttt{cgroup} tracking). Entries marked \textsc{TLE} indicate runs exceeding the one-hour time limit, while \textsc{MLE} denotes runs exceeding the 120~GiB memory limit.}
    \label{tab:memory}
    \vspace{0.5em}
    \small
    \setlength{\tabcolsep}{3.5pt}
    \begin{tabular*}{\textwidth}{@{\extracolsep{\fill}}l rrrrrrrrrr@{}}
        \toprule
        Method             & Cora & CiteSeer & Photo & Comp & Co-CS & PubMed & Co-Phys & Arxiv & Reddit & Prod \\
        \midrule
        \textsc{VieClus}   & 0.03 & 0.03     & 0.07  & 0.15 & 0.06  & 0.05   & 0.14    & 0.47  & 10.9   & TLE  \\
        \textsc{Leiden}    & 0.02 & 0.02     & 0.04  & 0.08 & 0.03  & 0.03   & 0.07    & 0.25  & 11.2   & 12.1 \\
        \textsc{Louvain}   & 0.02 & 0.02     & 0.04  & 0.08 & 0.03  & 0.03   & 0.07    & 0.25  & 11.2   & 12.1 \\
        \textsc{COMBO}     & 0.14 & 0.20     & 0.94  & 2.95 & 5.08  & TLE    & TLE     & MLE   & MLE    & MLE  \\
        \textsc{CNM}       & 0.02 & 0.02     & 0.04  & 0.07 & 0.04  & 0.04   & 0.07    & 0.25  & TLE    & TLE  \\
        \textsc{Infomap}   & 0.03 & 0.03     & 0.10  & 0.20 & 0.13  & 0.11   & 0.27    & 1.22  & 24.6   & 36.7 \\
        \textsc{Walktrap}  & 0.03 & 0.02     & 0.40  & 1.43 & 0.90  & 0.49   & 4.18    & 94.7  & TLE    & MLE  \\
        \textsc{CluStRE}   & 0.02 & 0.02     & 0.02  & 0.04 & 0.02  & 0.02   & 0.02    & 0.05  & 0.92   & 1.05 \\
        \textsc{Hollocou}  & 0.01 & 0.01     & 0.01  & 0.01 & 0.01  & 0.01   & 0.02    & 0.04  & 0.88   & 1.09 \\
        \textsc{Bayan}     & TLE  & TLE      & TLE   & TLE  & TLE   & TLE    & TLE     & MLE   & MLE    & MLE  \\
        \midrule
        \textsc{GNNS}      & 0.67 & 0.73     & 1.42  & 2.47 & 2.62  & 2.77   & 4.71    & 8.33  & 38.5   & 44.4 \\
        \textsc{DGCluster} & 0.48 & 0.50     & 1.01  & 2.12 & 1.03  & 1.08   & 1.84    & 5.82  & MLE    & MLE  \\
        \textsc{MAGI}      & 0.74 & 0.88     & 1.48  & 2.85 & 5.52  & 2.03   & 13.2    & 6.72  & 41.3   & TLE  \\
        \textsc{LIM}       & 0.63 & 0.73     & 2.04  & 4.79 & 6.27  & 6.49   & 20.0    & MLE   & MLE    & MLE  \\
        \textsc{DMoN}      & 0.41 & 0.49     & 1.39  & 3.01 & 2.42  & 1.14   & 5.55    & 13.4  & MLE    & MLE  \\
        \textsc{UCoDe}     & 0.57 & 0.67     & 1.66  & 4.60 & 6.48  & 6.61   & 21.1    & MLE   & MLE    & MLE  \\
        \textsc{CommDGI}   & 0.68 & 0.73     & 1.82  & 5.29 & 8.50  & 9.27   & 28.3    & MLE   & MLE    & MLE  \\
        \bottomrule
    \end{tabular*}
\end{table}

\begin{table}[H]
    \centering
    \caption{Number of completed training epochs/iterations on the \textsc{Ground-Truth} dataset under Protocol~A (single-threaded CPU, 1-hour limit). Target epoch budgets for neural models are 400 for \textsc{MAGI}, 300 for \textsc{DGCluster} and \textsc{LIM}, 1\,000 for \textsc{DMoN} and \textsc{UCoDe}, and 1\,001 for \textsc{CommDGI}. For \textsc{GNNS}, the table reports total recurrent steps across its 3-stage schedule ($10+10+30 = 50$ steps per vectorized batch of random initializations across $100$ initializations, where all $100$ initializations fit into a single $50$-step batch when $n \cdot k \le 10^8$ and split into multiple sequential batches of $50$ steps up to $100 \times 50 = 5\,000$ steps on larger graphs).}
    \label{tab:iterations}
    \vspace{0.5em}
    \small
    \setlength{\tabcolsep}{3.5pt}
    \begin{tabular*}{\textwidth}{@{\extracolsep{\fill}}l rrrrrrrrrr@{}}
        \toprule
        Method             & Cora & CiteSeer & Photo & Comp & Co-CS & PubMed & Co-Phys & Arxiv & Reddit & Prod \\
        \midrule
        \textsc{GNNS}      & 50   & 50       & 50    & 50   & 50    & 50     & 50      & 400   & 120    & 300 \\
        \textsc{DGCluster} & 300  & 300      & 300   & 300  & 300   & 300    & 300     & 270   & MLE    & MLE \\
        \textsc{MAGI}      & 400  & 400      & 400   & 142  & 50    & 140    & 12      & 5     & 7      & TLE \\
        \textsc{LIM}       & 300  & 300      & 300   & 300  & 300   & 300    & 111     & MLE   & MLE    & MLE \\
        \textsc{DMoN}      & 1000 & 1000     & 1000  & 1000 & 1000  & 1000   & 819     & 583   & MLE    & MLE \\
        \textsc{UCoDe}     & 1000 & 1000     & 1000  & 1000 & 960   & 1000   & 280     & MLE   & MLE    & MLE \\
        \textsc{CommDGI}   & 1001 & 1001     & 1001  & 986  & 564   & 560    & 166     & MLE   & MLE    & MLE \\
        \bottomrule
    \end{tabular*}
\end{table}

\section{Hardware Scaling Comparison (Protocol~S)}
\label{sec:par-seq}

\begin{table}[H]
    \centering
    \caption{Number of completed training epochs/iterations on the \textsc{Ground-Truth} dataset under Protocol~S on multi-core CPU ($p=32$, \texttt{device=cpu}, 1-hour limit, matched cluster budgets $k$ identical to Protocol~A). Target epoch budgets are 400 for \textsc{MAGI}, 300 for \textsc{DGCluster} and \textsc{LIM}, 1\,000 for \textsc{DMoN} and \textsc{UCoDe}, and 1\,001 for \textsc{CommDGI}. For \textsc{GNNS}, total recurrent steps ($50$ per batch of random initializations across $100$ initializations) increase with $n \cdot k$ up to $100 \times 50 = 5\,000$.}
    \label{tab:iterations_cpu32}
    \vspace{0.5em}
    \small
    \setlength{\tabcolsep}{3.5pt}
    \begin{tabular*}{\textwidth}{@{\extracolsep{\fill}}l rrrrrrrrrr@{}}
        \toprule
        Method             & Cora & CiteSeer & Photo & Comp & Co-CS & PubMed & Co-Phys & Arxiv & Reddit & Prod \\
        \midrule
        \textsc{GNNS}      & 50   & 50       & 50    & 50   & 50    & 50     & 50      & 400   & 500    & 2050 \\
        \textsc{DGCluster} & 300  & 300      & 300   & 300  & 300   & 300    & 300     & 300   & MLE    & MLE \\
        \textsc{MAGI}      & 400  & 400      & 400   & 314  & 185   & 380    & 51      & 15    & 17     & TLE \\
        \textsc{LIM}       & 300  & 300      & 300   & 300  & 300   & 300    & 300     & MLE   & MLE    & MLE \\
        \textsc{DMoN}      & 1000 & 1000     & 1000  & 1000 & 1000  & 1000   & 1000    & 1000  & MLE    & MLE \\
        \textsc{UCoDe}     & 1000 & 1000     & 1000  & 1000 & 1000  & 1000   & 1000    & MLE   & MLE    & MLE \\
        \textsc{CommDGI}   & 1001 & 1001     & 1001  & 1001 & 1001  & 1001   & 1001    & MLE   & MLE    & MLE \\
        \bottomrule
    \end{tabular*}
\end{table}

\begin{table}[H]
    \centering
    \caption{Number of completed training epochs/iterations on the \textsc{Ground-Truth} dataset under Protocol~S with GPU acceleration ($p=32$, \texttt{device=cuda} with an NVIDIA RTX~4090 GPU, 1-hour limit, matched cluster budgets $k$ identical to Protocol~A). Target epoch budgets and \textsc{GNNS} batch step counts follow Table~\ref{tab:iterations_cpu32}.}
    \label{tab:iterations_gpu}
    \vspace{0.5em}
    \small
    \setlength{\tabcolsep}{3.5pt}
    \begin{tabular*}{\textwidth}{@{\extracolsep{\fill}}l rrrrrrrrrr@{}}
        \toprule
        Method             & Cora & CiteSeer & Photo & Comp & Co-CS & PubMed & Co-Phys & Arxiv & Reddit & Prod \\
        \midrule
        \textsc{GNNS}      & 50   & 50       & 50    & 50   & 50    & 50     & 50      & 400   & 500    & 5000 \\
        \textsc{DGCluster} & 300  & 300      & 300   & 300  & 300   & 300    & 300     & 300   & MLE    & MLE \\
        \textsc{MAGI}      & 400  & 400      & 400   & 400  & 400   & 400    & 165     & 32    & 25     & TLE \\
        \textsc{LIM}       & 300  & 300      & 300   & 300  & 300   & 300    & 300     & MLE   & MLE    & MLE \\
        \textsc{DMoN}      & 1000 & 1000     & 1000  & 1000 & 1000  & 1000   & 1000    & 1000  & MLE    & MLE \\
        \textsc{UCoDe}     & 1000 & 1000     & 1000  & 1000 & 1000  & 1000   & 1000    & MLE   & MLE    & MLE \\
        \textsc{CommDGI}   & 1001 & 1001     & 1001  & 1001 & 1001  & 1001   & MLE     & MLE   & MLE    & MLE \\
        \bottomrule
    \end{tabular*}
\end{table}

\begin{table}[H]
    \centering
    \caption{Execution time in seconds across hardware configurations on the \textsc{Ground-Truth} dataset comparing Protocol~A ($t_1$: 1~CPU thread) against Protocol~S ($t_{32}$: 32~CPU threads, $t_{\text{GPU}}$: 32~CPU threads + NVIDIA RTX~4090 GPU) under identical cluster budgets $k$. Top panel: small-to-medium graphs. Bottom panel: medium-to-large graphs. \textsc{VieClus} is omitted as it is an anytime evolutionary algorithm with a fixed 1-hour time budget rather than a converging iterative solver.}
    \label{tab:par-seq}
    \vspace{0.5em}
    \small
    \setlength{\tabcolsep}{2.0pt}
    \begin{tabular*}{\textwidth}{@{\extracolsep{\fill}}l rrr rrr rrr rrr rrr@{}}
        \toprule
        & \multicolumn{3}{c}{\textbf{Cora}} & \multicolumn{3}{c}{\textbf{CiteSeer}} & \multicolumn{3}{c}{\textbf{Photo}} & \multicolumn{3}{c}{\textbf{Comp}} & \multicolumn{3}{c}{\textbf{Co-CS}} \\
        \cmidrule(lr){2-4} \cmidrule(lr){5-7} \cmidrule(lr){8-10} \cmidrule(lr){11-13} \cmidrule(lr){14-16}
        Method & $t_1$ & $t_{32}$ & $t_{\text{GPU}}$ & $t_1$ & $t_{32}$ & $t_{\text{GPU}}$ & $t_1$ & $t_{32}$ & $t_{\text{GPU}}$ & $t_1$ & $t_{32}$ & $t_{\text{GPU}}$ & $t_1$ & $t_{32}$ & $t_{\text{GPU}}$ \\
        \midrule
        \textsc{GNNS}      & 5.27 & 1.73 & 0.25 & 6.69 & 1.90 & 0.19 & 19.9 & 4.19 & 0.49 & 45.1 & 11.5 & 1.26 & 48.4 & 12.0 & 0.73 \\
        \textsc{DGCluster} & 25.6 & 6.71 & 2.47 & 43.4 & 8.15 & 2.14 & 287  & 68.2 & 5.98 & 604  & 132  & 9.69 & 494  & 74.8 & 7.51 \\
        \textsc{MAGI}      & 162  & 90.5 & 60.8 & 301  & 121  & 64.8 & 3015 & 1587 & 561  & 3606 & 3605 & 1630 & 3616 & 3607 & 2438 \\
        \textsc{LIM}       & 66.4 & 7.02 & 0.97 & 140  & 17.5 & 1.08 & 695  & 104  & 3.69 & 1877 & 239  & 9.12 & 2960 & 303  & 11.7 \\
        \textsc{DMoN}      & 93.8 & 35.1 & 22.3 & 197  & 66.1 & 21.4 & 480  & 158  & 56.4 & 971  & 292  & 95.2 & 1862 & 240  & 49.5 \\
        \textsc{UCoDe}     & 91.4 & 10.7 & 1.93 & 184  & 18.7 & 1.98 & 559  & 45.1 & 3.72 & 1740 & 142  & 9.46 & 3605 & 275  & 17.1 \\
        \textsc{CommDGI}   & 107  & 24.6 & 3.56 & 258  & 60.3 & 3.67 & 1217 & 274  & 7.54 & 3603 & 685  & 19.4 & 3605 & 1034 & 31.7 \\
        \bottomrule
    \end{tabular*}

    \vspace{0.8em}

    \begin{tabular*}{\textwidth}{@{\extracolsep{\fill}}l rrr rrr rrr rrr rrr@{}}
        \toprule
        & \multicolumn{3}{c}{\textbf{PubMed}} & \multicolumn{3}{c}{\textbf{Co-Phys}} & \multicolumn{3}{c}{\textbf{Arxiv}} & \multicolumn{3}{c}{\textbf{Reddit}} & \multicolumn{3}{c}{\textbf{Prod}} \\
        \cmidrule(lr){2-4} \cmidrule(lr){5-7} \cmidrule(lr){8-10} \cmidrule(lr){11-13} \cmidrule(lr){14-16}
        Method & $t_1$ & $t_{32}$ & $t_{\text{GPU}}$ & $t_1$ & $t_{32}$ & $t_{\text{GPU}}$ & $t_1$ & $t_{32}$ & $t_{\text{GPU}}$ & $t_1$ & $t_{32}$ & $t_{\text{GPU}}$ & $t_1$ & $t_{32}$ & $t_{\text{GPU}}$ \\
        \midrule
        \textsc{GNNS}      & 50.9 & 12.6 & 0.65 & 99.0 & 21.4 & 1.40 & 1130 & 232  & 13.8 & 4129 & 1421 & 220  & 3966 & 3836 & 1667 \\
        \textsc{DGCluster} & 212  & 41.0 & 6.63 & 1266 & 187  & 17.3 & 3613 & 846  & 76.9 & MLE  & MLE  & MLE  & MLE  & MLE  & MLE \\
        \textsc{MAGI}      & 3603 & 3604 & 1542 & 3646 & 3613 & 3607 & 3827 & 3678 & 3676 & 3825 & 3712 & 3707 & TLE  & TLE  & TLE \\
        \textsc{LIM}       & 2839 & 286  & 11.2 & 3615 & 912  & 40.5 & MLE  & MLE  & MLE  & MLE  & MLE  & MLE  & MLE  & MLE  & MLE \\
        \textsc{DMoN}      & 427  & 130  & 30.9 & 3604 & 596  & 130  & 3605 & 1936 & 541  & MLE  & MLE  & MLE  & MLE  & MLE  & MLE \\
        \textsc{UCoDe}     & 3551 & 261  & 16.7 & 3616 & 937  & 52.1 & MLE  & MLE  & MLE  & MLE  & MLE  & MLE  & MLE  & MLE  & MLE \\
        \textsc{CommDGI}   & 3606 & 1221 & 32.2 & 3625 & 3591 & MLE  & MLE  & MLE  & MLE  & MLE  & MLE  & MLE  & MLE  & MLE  & MLE \\
        \bottomrule
    \end{tabular*}
\end{table}

\section{Detailed Quality Results}
\label{sec:detailed-results}

\begin{table}[H]
    \centering
    \caption{Modularity scores on the \textsc{Ground-Truth} dataset under Protocol~A (single-threaded CPU, 1-hour limit). Bold indicates the highest modularity per instance (evaluated at full precision). Classical combinatorial methods are separated from continuous and learning-based methods by a midrule.}
    \label{tab:mod_gt}
    \vspace{0.5em}
    \small
    \setlength{\tabcolsep}{3.5pt}
    \begin{tabular*}{\textwidth}{@{\extracolsep{\fill}}l rrrrrrrrrr@{}}
        \toprule
        Method & Cora & CiteSeer & Photo & Comp & Co-CS & PubMed & Co-Phys & Arxiv & Reddit & Prod \\
        \midrule
        \textsc{VieClus} & \textbf{0.825} & \textbf{0.894} & \textbf{0.740} & \textbf{0.642} & \textbf{0.759} & \textbf{0.790} & \textbf{0.696} & \textbf{0.718} & \textbf{0.742} & TLE \\
        \textsc{Leiden} & 0.822 & 0.893 & 0.740 & 0.641 & 0.753 & 0.784 & 0.688 & 0.715 & 0.742 & \textbf{0.882} \\
        \textsc{Louvain} & 0.815 & 0.890 & 0.739 & 0.639 & 0.739 & 0.771 & 0.668 & 0.709 & 0.739 & 0.877 \\
        \textsc{COMBO} & 0.824 & 0.893 & 0.740 & 0.641 & 0.755 & TLE & TLE & MLE & MLE & MLE \\
        \textsc{CNM} & 0.807 & 0.874 & 0.652 & 0.539 & 0.655 & 0.727 & 0.526 & 0.611 & TLE & TLE \\
        \textsc{Infomap} & 0.799 & 0.877 & 0.615 & 0.596 & 0.713 & 0.732 & 0.596 & 0.635 & 0.157 & 0.026 \\
        \textsc{Walktrap} & 0.765 & 0.826 & 0.703 & 0.597 & 0.686 & 0.711 & 0.567 & 0.573 & TLE & MLE \\
        \textsc{CluStRE} & 0.550 & 0.612 & 0.545 & 0.422 & 0.416 & 0.386 & 0.372 & 0.398 & 0.656 & 0.664 \\
        \textsc{Hollocou} & 0.406 & 0.683 & 0.394 & 0.201 & 0.301 & 0.355 & 0.255 & 0.177 & 0.032 & 0.157 \\
        \textsc{Bayan} & TLE & TLE & TLE & TLE & TLE & TLE & TLE & MLE & MLE & MLE \\
        \midrule
        \textsc{GNNS} & 0.770 & 0.827 & 0.723 & 0.631 & 0.726 & 0.731 & 0.649 & 0.679 & 0.738 & 0.828 \\
        \textsc{DGCluster} & 0.809 & 0.876 & 0.715 & 0.617 & 0.748 & 0.739 & 0.677 & 0.662 & MLE & MLE \\
        \textsc{MAGI} & 0.749 & 0.722 & 0.721 & 0.617 & 0.731 & 0.612 & 0.622 & 0.561 & 0.691 & TLE \\
        \textsc{LIM} & 0.771 & 0.814 & 0.646 & 0.556 & 0.654 & 0.656 & 0.573 & MLE & MLE & MLE \\
        \textsc{DMoN} & 0.775 & 0.839 & 0.269 & 0.181 & 0.727 & 0.646 & 0.656 & 0.486 & MLE & MLE \\
        \textsc{UCoDe} & 0.685 & 0.705 & 0.565 & 0.504 & 0.675 & 0.626 & 0.542 & MLE & MLE & MLE \\
        \textsc{CommDGI} & 0.716 & 0.698 & 0.455 & 0.400 & 0.709 & 0.484 & 0.568 & MLE & MLE & MLE \\
        \bottomrule
    \end{tabular*}
\end{table}

\begin{table}[H]
    \centering
    \caption{Normalized Mutual Information (NMI) scores on the \textsc{Ground-Truth} dataset under Protocol~A (single-threaded CPU, 1-hour limit), evaluated on each solver's highest-modularity partition across five trials. Bold indicates the highest NMI per instance. The bottom reference row reports feature-only $k$-means ($k = |C|$ on raw node attributes, lowest inertia across five seeds, using mini-batch $k$-means for \texttt{reddit} and \texttt{ogbn-products}).}
    \label{tab:nmi_gt}
    \vspace{0.5em}
    \small
    \setlength{\tabcolsep}{3.5pt}
    \begin{tabular*}{\textwidth}{@{\extracolsep{\fill}}l rrrrrrrrrr@{}}
        \toprule
        Method & Cora & CiteSeer & Photo & Comp & Co-CS & PubMed & Co-Phys & Arxiv & Reddit & Prod \\
        \midrule
        \textsc{VieClus} & 0.481 & 0.377 & 0.664 & 0.547 & 0.656 & 0.237 & 0.528 & 0.425 & 0.829 & TLE \\
        \textsc{Leiden} & 0.486 & 0.374 & 0.670 & 0.541 & 0.626 & 0.234 & 0.518 & 0.414 & 0.828 & \textbf{0.546} \\
        \textsc{Louvain} & 0.470 & 0.373 & 0.671 & 0.537 & 0.592 & 0.229 & 0.478 & 0.403 & 0.811 & 0.524 \\
        \textsc{COMBO} & 0.472 & 0.311 & 0.651 & 0.536 & 0.640 & TLE & TLE & MLE & MLE & MLE \\
        \textsc{CNM} & 0.488 & 0.378 & 0.570 & 0.398 & 0.507 & 0.243 & 0.301 & 0.334 & TLE & TLE \\
        \textsc{Infomap} & 0.476 & 0.374 & 0.573 & 0.545 & 0.595 & 0.259 & 0.556 & 0.427 & 0.389 & 0.083 \\
        \textsc{Walktrap} & 0.469 & 0.400 & 0.609 & 0.520 & 0.539 & 0.234 & 0.431 & \textbf{0.467} & TLE & MLE \\
        \textsc{CluStRE} & 0.463 & 0.419 & 0.516 & 0.464 & 0.486 & 0.273 & 0.365 & 0.445 & 0.744 & 0.450 \\
        \textsc{Hollocou} & 0.339 & 0.405 & 0.389 & 0.256 & 0.310 & 0.213 & 0.257 & 0.347 & 0.291 & 0.358 \\
        \textsc{Bayan} & TLE & TLE & TLE & TLE & TLE & TLE & TLE & MLE & MLE & MLE \\
        \midrule
        \textsc{GNNS} & 0.281 & 0.063 & 0.578 & 0.474 & 0.526 & 0.119 & 0.323 & 0.263 & 0.822 & 0.314 \\
        \textsc{DGCluster} & 0.504 & 0.272 & \textbf{0.700} & 0.520 & 0.713 & 0.283 & 0.574 & 0.411 & MLE & MLE \\
        \textsc{MAGI} & 0.476 & 0.257 & 0.688 & \textbf{0.570} & 0.660 & 0.306 & 0.533 & 0.439 & \textbf{0.870} & TLE \\
        \textsc{LIM} & 0.546 & 0.325 & 0.658 & 0.450 & 0.640 & 0.251 & 0.545 & MLE & MLE & MLE \\
        \textsc{DMoN} & 0.504 & 0.307 & 0.172 & 0.166 & 0.712 & 0.273 & 0.563 & 0.368 & MLE & MLE \\
        \textsc{UCoDe} & \textbf{0.565} & \textbf{0.430} & 0.539 & 0.385 & 0.703 & 0.221 & 0.507 & MLE & MLE & MLE \\
        \textsc{CommDGI} & 0.509 & 0.345 & 0.355 & 0.268 & \textbf{0.743} & \textbf{0.338} & \textbf{0.611} & MLE & MLE & MLE \\
        \midrule
        \textsc{$k$-Means} (feat.) & 0.167 & 0.218 & 0.127 & 0.133 & 0.571 & 0.312 & 0.378 & 0.224 & 0.230 & 0.228 \\
        \bottomrule
    \end{tabular*}
\end{table}

\begin{table}[H]
    \centering
    \caption{Adjusted Rand Index (ARI) scores on the \textsc{Ground-Truth} dataset under Protocol~A (single-threaded CPU, 1-hour limit), evaluated on each solver's highest-modularity partition across five trials. Bold indicates the highest ARI per instance. The bottom reference row reports feature-only $k$-means ($k = |C|$ on raw node attributes).}
    \label{tab:ari_gt}
    \vspace{0.5em}
    \small
    \setlength{\tabcolsep}{3.5pt}
    \begin{tabular*}{\textwidth}{@{\extracolsep{\fill}}l rrrrrrrrrr@{}}
        \toprule
        Method & Cora & CiteSeer & Photo & Comp & Co-CS & PubMed & Co-Phys & Arxiv & Reddit & Prod \\
        \midrule
        \textsc{VieClus} & 0.238 & 0.098 & 0.560 & 0.300 & 0.514 & 0.086 & 0.231 & 0.257 & 0.710 & TLE \\
        \textsc{Leiden} & 0.264 & 0.098 & 0.556 & 0.294 & 0.476 & 0.093 & 0.249 & 0.258 & 0.710 & \textbf{0.328} \\
        \textsc{Louvain} & 0.261 & 0.094 & 0.555 & 0.295 & 0.436 & 0.099 & 0.234 & 0.255 & 0.662 & 0.302 \\
        \textsc{COMBO} & 0.263 & 0.098 & 0.557 & 0.297 & 0.509 & TLE & TLE & MLE & MLE & MLE \\
        \textsc{CNM} & 0.279 & 0.121 & 0.439 & 0.173 & 0.415 & 0.173 & 0.233 & 0.263 & TLE & TLE \\
        \textsc{Infomap} & 0.281 & 0.140 & 0.351 & 0.301 & 0.566 & 0.224 & \textbf{0.501} & \textbf{0.377} & 0.038 & $-$0.018 \\
        \textsc{Walktrap} & 0.190 & 0.125 & 0.420 & 0.320 & 0.351 & 0.080 & 0.214 & 0.245 & TLE & MLE \\
        \textsc{CluStRE} & 0.021 & 0.008 & 0.168 & 0.100 & 0.018 & 0.002 & 0.003 & 0.048 & 0.684 & 0.016 \\
        \textsc{Hollocou} & 0.062 & 0.107 & 0.244 & 0.094 & 0.106 & 0.036 & 0.051 & 0.026 & 0.027 & 0.003 \\
        \textsc{Bayan} & TLE & TLE & TLE & TLE & TLE & TLE & TLE & MLE & MLE & MLE \\
        \midrule
        \textsc{GNNS} & 0.172 & 0.031 & 0.506 & 0.258 & 0.382 & 0.053 & 0.163 & 0.182 & 0.727 & 0.190 \\
        \textsc{DGCluster} & 0.333 & 0.133 & 0.599 & 0.364 & 0.613 & 0.161 & 0.277 & 0.309 & MLE & MLE \\
        \textsc{MAGI} & 0.376 & 0.106 & \textbf{0.604} & \textbf{0.404} & 0.501 & \textbf{0.294} & 0.374 & 0.239 & \textbf{0.904} & TLE \\
        \textsc{LIM} & 0.412 & 0.292 & 0.492 & 0.315 & 0.495 & 0.208 & 0.395 & MLE & MLE & MLE \\
        \textsc{DMoN} & 0.330 & 0.204 & 0.071 & 0.047 & 0.550 & 0.108 & 0.229 & 0.165 & MLE & MLE \\
        \textsc{UCoDe} & \textbf{0.510} & \textbf{0.435} & 0.389 & 0.266 & 0.563 & 0.179 & 0.312 & MLE & MLE & MLE \\
        \textsc{CommDGI} & 0.430 & 0.346 & 0.249 & 0.201 & \textbf{0.707} & 0.293 & 0.483 & MLE & MLE & MLE \\
        \midrule
        \textsc{$k$-Means} (feat.) & 0.091 & 0.161 & 0.051 & 0.072 & 0.320 & 0.280 & 0.143 & 0.071 & 0.066 & 0.059 \\
        \bottomrule
    \end{tabular*}
\end{table}

\begin{table}[H]
    \centering
    \caption{Modularity scores on the \textsc{DIMACS} benchmark suite under Protocol~A (single-threaded CPU, 1-hour limit): Small-scale networks ($n \le 1\,133$). Bold indicates the highest modularity per instance (at full precision). Columns with a gray background indicate instances where \textsc{Bayan} terminated with the globally optimal modularity in our benchmark run. An asterisk ($^*$) marks additional instances whose global optimum is known from the literature~\cite{bayan2024,maxsat2025}, but where \textsc{Bayan} did not prove optimality within our 1-hour limit (\texttt{adjnoun} found the optimal $0.313$ partition but still had a $23.6\%$ optimality gap at timeout, and \texttt{jazz} timed out). Scores of $0.000$ denote collapse to a single community ($k=1$). Entries marked \textsc{ERR} indicate runtime failures (for \textsc{LIM}, when \textsc{Louvain} initialization at $\gamma = 0.3$ collapses to one cluster).}
    \label{tab:mod_dimacs_small}
    \vspace{0.5em}
    \small
    \setlength{\tabcolsep}{2.9pt}
    \setlength{\aboverulesep}{0pt}
    \setlength{\belowrulesep}{0pt}
    \setlength{\extrarowheight}{1.5pt}
    \begin{tabular}{l >{\columncolor{gray!12}}r >{\columncolor{gray!12}}r >{\columncolor{gray!12}}r >{\columncolor{gray!12}}r >{\columncolor{gray!12}}r r >{\columncolor{gray!12}}r r r r r}
        \toprule
        Method & karate & chesap. & dolph. & lesmis & polbks. & adjnoun$^*$ & footb. & jazz$^*$ & celeg-n & celeg-m & email \\
        \midrule
        \textsc{VieClus} & \textbf{0.420} & \textbf{0.266} & \textbf{0.529} & \textbf{0.560} & \textbf{0.527} & \textbf{0.313} & \textbf{0.605} & \textbf{0.445} & \textbf{0.406} & \textbf{0.453} & \textbf{0.583} \\
        \textsc{Leiden} & \textbf{0.420} & \textbf{0.266} & 0.528 & \textbf{0.560} & \textbf{0.527} & 0.311 & \textbf{0.605} & \textbf{0.445} & 0.406 & 0.450 & 0.580 \\
        \textsc{Louvain} & 0.419 & \textbf{0.266} & 0.528 & 0.558 & 0.527 & 0.303 & \textbf{0.605} & 0.445 & 0.398 & 0.443 & 0.569 \\
        \textsc{COMBO} & \textbf{0.420} & \textbf{0.266} & 0.527 & \textbf{0.560} & \textbf{0.527} & 0.311 & \textbf{0.605} & 0.444 & 0.406 & 0.453 & 0.583 \\
        \textsc{CNM} & 0.381 & 0.249 & 0.495 & 0.501 & 0.502 & 0.295 & 0.550 & 0.439 & 0.372 & 0.405 & 0.507 \\
        \textsc{Infomap} & 0.402 & 0.000 & \textbf{0.529} & 0.551 & 0.527 & 0.009 & 0.603 & 0.443 & 0.394 & 0.423 & 0.539 \\
        \textsc{Walktrap} & 0.353 & 0.226 & 0.489 & 0.521 & 0.507 & 0.216 & 0.603 & 0.438 & 0.353 & 0.349 & 0.531 \\
        \textsc{CluStRE} & 0.251 & 0.198 & 0.355 & 0.516 & 0.482 & 0.250 & 0.420 & 0.382 & 0.296 & 0.296 & 0.434 \\
        \textsc{Hollocou} & 0.020 & 0.000 & 0.279 & 0.006 & 0.007 & 0.000 & 0.000 & 0.001 & 0.000 & 0.003 & 0.003 \\
        \textsc{Bayan} & \textbf{0.420} & \textbf{0.266} & \textbf{0.529} & \textbf{0.560} & \textbf{0.527} & \textbf{0.313} & \textbf{0.605} & TLE & TLE & TLE & TLE \\
        \midrule
        \textsc{GNNS} & \textbf{0.420} & \textbf{0.266} & \textbf{0.529} & \textbf{0.560} & 0.527 & 0.308 & \textbf{0.605} & \textbf{0.445} & 0.406 & 0.439 & 0.572 \\
        \textsc{DGCluster} & \textbf{0.420} & \textbf{0.266} & 0.528 & 0.558 & 0.513 & 0.303 & 0.604 & 0.444 & 0.396 & 0.438 & 0.558 \\
        \textsc{MAGI} & 0.260 & $-$0.020 & 0.189 & 0.279 & 0.129 & 0.013 & 0.127 & 0.020 & 0.024 & 0.047 & 0.018 \\
        \textsc{LIM} & ERR & ERR & 0.000 & 0.000 & 0.000 & ERR & 0.000 & 0.000 & ERR & 0.000 & 0.000 \\
        \textsc{DMoN} & 0.337 & 0.204 & 0.470 & 0.538 & 0.424 & 0.264 & 0.589 & 0.288 & 0.292 & 0.355 & 0.426 \\
        \textsc{UCoDe} & 0.402 & 0.262 & 0.525 & 0.553 & 0.519 & 0.286 & 0.584 & 0.439 & 0.365 & 0.363 & 0.372 \\
        \textsc{CommDGI} & \textbf{0.420} & 0.250 & 0.506 & 0.540 & 0.521 & 0.261 & 0.595 & 0.406 & 0.359 & 0.356 & 0.294 \\
        \bottomrule
    \end{tabular}
\end{table}

\begin{table}[H]
    \centering
    \caption{Modularity scores on the \textsc{DIMACS} benchmark suite under Protocol~A (single-threaded CPU, 1-hour limit): Medium-scale networks ($1.5\,\text{k} \le n \le 100\,\text{k}$). Bold indicates the highest modularity per instance (at full precision).}
    \label{tab:mod_dimacs_med}
    \vspace{0.5em}
    \small
    \setlength{\tabcolsep}{1.2pt}
    \begin{tabular*}{\textwidth}{@{\extracolsep{\fill}}l rrrrrrrrrrr@{}}
        \toprule
        Method & polblogs & netsci & power & hep-th & PGPgiant & astro-ph & cond-mat & as-22j & cond-03 & cond-05 & pref-att \\
        \midrule
        \textsc{VieClus} & \textbf{0.427} & \textbf{0.960} & \textbf{0.941} & \textbf{0.858} & \textbf{0.887} & \textbf{0.746} & \textbf{0.855} & \textbf{0.679} & \textbf{0.782} & \textbf{0.750} & \textbf{0.311} \\
        \textsc{Leiden} & \textbf{0.427} & 0.960 & 0.939 & 0.855 & 0.886 & 0.740 & 0.851 & 0.677 & 0.775 & 0.742 & 0.296 \\
        \textsc{Louvain} & 0.427 & 0.959 & 0.936 & 0.852 & 0.883 & 0.734 & 0.846 & 0.662 & 0.766 & 0.729 & 0.291 \\
        \textsc{COMBO} & 0.427 & 0.960 & 0.939 & 0.855 & 0.880 & 0.737 & 0.844 & TLE & TLE & TLE & MLE \\
        \textsc{CNM} & 0.427 & 0.955 & 0.934 & 0.811 & 0.852 & 0.624 & 0.777 & 0.626 & 0.679 & 0.654 & 0.277 \\
        \textsc{Infomap} & 0.425 & 0.958 & 0.795 & 0.847 & 0.131 & 0.667 & 0.841 & 0.614 & 0.664 & 0.661 & 0.192 \\
        \textsc{Walktrap} & 0.425 & 0.956 & 0.831 & 0.756 & 0.789 & 0.636 & 0.742 & 0.586 & 0.646 & 0.599 & 0.151 \\
        \textsc{CluStRE} & 0.276 & 0.929 & 0.633 & 0.732 & 0.599 & 0.627 & 0.746 & 0.541 & 0.656 & 0.612 & 0.260 \\
        \textsc{Hollocou} & 0.003 & 0.880 & 0.635 & 0.515 & 0.506 & 0.342 & 0.505 & 0.149 & 0.391 & 0.339 & 0.135 \\
        \textsc{Bayan} & TLE & 0.960 & TLE & TLE & TLE & TLE & TLE & TLE & TLE & TLE & TLE \\
        \midrule
        \textsc{GNNS} & 0.427 & 0.929 & 0.843 & 0.803 & 0.852 & 0.701 & 0.787 & 0.643 & 0.715 & 0.676 & 0.240 \\
        \textsc{DGCluster} & 0.424 & 0.931 & 0.521 & 0.584 & 0.565 & 0.571 & 0.570 & 0.507 & 0.485 & 0.446 & 0.082 \\
        \textsc{MAGI} & 0.001 & 0.388 & 0.913 & 0.799 & 0.821 & 0.562 & 0.725 & 0.408 & 0.499 & 0.417 & 0.027 \\
        \textsc{LIM} & 0.402 & 0.823 & 0.426 & 0.461 & 0.420 & 0.507 & 0.492 & 0.315 & 0.392 & 0.272 & MLE \\
        \textsc{DMoN} & 0.182 & 0.870 & 0.542 & 0.564 & 0.557 & 0.525 & 0.543 & 0.173 & 0.418 & 0.359 & 0.035 \\
        \textsc{UCoDe} & 0.359 & 0.697 & 0.391 & 0.394 & 0.390 & 0.376 & 0.358 & 0.103 & 0.174 & 0.143 & MLE \\
        \textsc{CommDGI} & 0.004 & 0.756 & 0.350 & 0.388 & 0.397 & 0.391 & 0.368 & 0.083 & 0.261 & 0.221 & MLE \\
        \bottomrule
    \end{tabular*}
\end{table}

\begin{table}[H]
    \centering
    \caption{Modularity scores on the \textsc{DIMACS} benchmark suite under Protocol~A (single-threaded CPU, 1-hour limit): Large and web-scale networks ($100\,\text{k} \le n \le 105\,\text{M}$). Bold indicates the highest modularity per instance (at full precision). On \texttt{uk-2007-05} ($3.3$~billion edges), \textsc{VieClus} terminates with \textsc{ERR} due to 32-bit edge-index overflow.}
    \label{tab:mod_dimacs_large}
    \vspace{0.5em}
    \small
    \setlength{\tabcolsep}{1.2pt}
    \begin{tabular*}{\textwidth}{@{\extracolsep{\fill}}l rrrrrrrrrr@{}}
        \toprule
        Method & smallwld & G-pin-pout & caida & cnr-2000 & eu-2005 & in-2004 & road-cent & uk-2002 & road-usa & uk-2007 \\
        \midrule
        \textsc{VieClus} & \textbf{0.793} & \textbf{0.500} & \textbf{0.873} & \textbf{0.913} & \textbf{0.942} & \textbf{0.981} & \textbf{0.998} & TLE & \textbf{0.998} & ERR \\
        \textsc{Leiden} & 0.793 & 0.488 & 0.870 & 0.913 & 0.941 & 0.981 & 0.998 & \textbf{0.990} & 0.998 & MLE \\
        \textsc{Louvain} & 0.793 & 0.389 & 0.863 & 0.913 & 0.939 & 0.980 & 0.997 & TLE & 0.998 & MLE \\
        \textsc{COMBO} & MLE & MLE & MLE & MLE & MLE & MLE & MLE & MLE & MLE & MLE \\
        \textsc{CNM} & 0.786 & 0.324 & 0.774 & 0.900 & TLE & 0.968 & 0.997 & MLE & 0.998 & MLE \\
        \textsc{Infomap} & 0.791 & 0.477 & 0.864 & 0.551 & 0.523 & 0.884 & TLE & 0.688 & TLE & MLE \\
        \textsc{Walktrap} & 0.745 & 0.351 & 0.682 & 0.863 & MLE & MLE & TLE & MLE & TLE & MLE \\
        \textsc{CluStRE} & 0.694 & 0.200 & 0.731 & 0.592 & 0.736 & 0.712 & 0.595 & 0.699 & 0.643 & \textbf{0.694} \\
        \textsc{Hollocou} & 0.323 & 0.154 & 0.391 & 0.447 & 0.231 & 0.600 & 0.671 & 0.621 & 0.671 & 0.271 \\
        \textsc{Bayan} & TLE & TLE & MLE & MLE & MLE & MLE & MLE & MLE & MLE & MLE \\
        \midrule
        \textsc{GNNS} & 0.692 & 0.497 & 0.832 & 0.902 & 0.927 & 0.969 & MLE & MLE & MLE & MLE \\
        \textsc{DGCluster} & 0.309 & 0.085 & 0.394 & 0.779 & 0.599 & 0.551 & MLE & MLE & MLE & MLE \\
        \textsc{MAGI} & 0.413 & 0.049 & TLE & TLE & TLE & TLE & TLE & MLE & TLE & MLE \\
        \textsc{LIM} & MLE & MLE & MLE & MLE & MLE & MLE & MLE & MLE & MLE & MLE \\
        \textsc{DMoN} & 0.244 & 0.041 & 0.137 & 0.125 & MLE & MLE & MLE & MLE & MLE & MLE \\
        \textsc{UCoDe} & MLE & MLE & MLE & MLE & MLE & MLE & MLE & MLE & MLE & MLE \\
        \textsc{CommDGI} & MLE & MLE & MLE & MLE & MLE & MLE & MLE & MLE & MLE & MLE \\
        \bottomrule
    \end{tabular*}
\end{table}


\end{document}